\documentclass[a4paper, reqno, draft]{amsart}
\usepackage{amsthm,amsmath,amssymb,color,geometry}
\usepackage{enumerate}
\usepackage{yfonts,cite,paralist}
\usepackage[normalem]{ulem}
\usepackage[final]{hyperref}

\newcommand{\e}{\epsilon}

\newcommand{\R}{\mathbb{R}}

\newcommand{\N}{\mathbb{N}}

\newcommand{\be}{\begin{equation}}
\newcommand {\ee} {\end{equation}}

\theoremstyle{plain}
\newtheorem{thm}{Theorem}[section]
\newtheorem{lem}[thm]{Lemma}
\newtheorem{cor}[thm]{Corollary}

\theoremstyle{definition}
\newtheorem{defn}[thm]{Definition}

\theoremstyle{remark}
\newtheorem{rmk}[thm]{Remark}

\makeatletter
\@namedef{subjclassname@2020}{%
  \textup{2020} Mathematics Subject Classification}
\makeatother

\begin{document}
\title[Hartree--Fock excited states]{Excited states for the Hartree--Fock equations with interactions of arbitrary sign}

\author[E. Jeon]{Eunchan Jeon}
\address{Institute of Industrial and Applied Mathematics, Chungbuk National University, 1, Chungdae-ro, Seowon-gu, Cheongju-si, Chungcheongbuk-do 28644, Republic of Korea}
\email{jec2026@chungbuk.ac.kr}

\author[S. Jin]{Sangdon Jin}
\address{Department of Mathematics Education, Chungbuk National University, 1 Chungdaero Seowon-Gu, Cheongju 28644, Republic of Korea}
\email{sangdonjin@cbnu.ac.kr}

\begin{abstract} 
We study excited states of the Hartree--Fock energy. For neutral or positively charged atoms and molecules,
Lions \cite{Lio87} proved that the Hartree--Fock energy has infinitely many critical points,
whose energies converge to zero.    Lewin  \cite{Lewin18} later showed that the Hartree--Fock
energy satisfies the Palais--Smale condition below the ground state energy of
$N-1$ particles when the interaction is nonnegative, and obtained infinitely
many critical points below this level. We extend Lewin's results to
interactions of arbitrary sign: we prove the Palais--Smale condition below a threshold which replaces the ground state energy of $N-1$ particles, obtain critical points at all min--max levels below this
threshold, and show that there are infinitely many   excited states of atoms and
molecules for a class of sign-changing interactions.
\end{abstract}

\date{\today}
\subjclass[2020]{35Q40, 81V55, 35J50}
\keywords{ Hartree--Fock theory, excited states, Palais--Smale condition,
min--max methods}
\maketitle

\section{\bf Introduction}\label{sec:intro}
 A system of $N$ electrons in an atom or a molecule is described by the $N$-body Schr\"odinger operator
\begin{equation}\label{linear schrodinger operator}
  H^V(N)=\sum_{j=1}^N\big(-\Delta_{x_j}+V(x_j)\big)+\sum_{1\le j<\ell\le N}w(x_j-x_\ell)
\end{equation}
acting on $\bigwedge_1^N L^2(\mathbb{R}^3)$, the space of antisymmetric
functions in $L^2(\mathbb{R}^{3N})$, where

\[
  V(x)=-\sum_{m=1}^M\frac{z_m}{|x-R_m|} \ \ \text{ and  } \ \  w(x)=\frac{1}{|x|}.
\]
Here $z_m>0$ and $R_m\in\mathbb{R}^3$ are the charges and positions of the nuclei,
and $Z=\sum_{m=1}^M z_m$ is the total nuclear charge. Since the wavefunctions are functions on $\mathbb R^{3N}$, a direct computation of the spectrum of $H^V(N)$ is out of reach unless $N$ is  small. In Hartree--Fock (HF) theory, the energy is
restricted to Slater determinants, which leads to a nonlinear problem for $N$
orbitals in $\mathbb{R}^3$. The HF model is one of the standard approximations
in quantum chemistry (see  \cite{SzaOst82, LeBLio05}), and estimates on its accuracy for large atoms and molecules are known \cite{Bac92, Bac93}.
  HF theory is mostly used
for ground states, but there is numerical work showing that higher critical points
of the HF energy can provide accurate models for excited states
 \cite{BarGilGil14}  (see also \cite{TasTheTha13}). In this paper, we prove the existence of HF excited states for general two-body interactions.

For atoms and molecules with $N<Z+1$,  
the existence of an HF minimizer was proved by Lieb and Simon \cite{LieSim77} (see also Lions \cite{Lio87}). Their argument uses the weak lower semicontinuity of
the HF energy, which relies on $w\ge0$. For general
$V,w\in L^{3/2}(\mathbb{R}^3)+L^\infty_\epsilon(\mathbb{R}^3)$\footnote{We say that $W\in L^{3/2}(\R^3)+L^\infty_\epsilon(\R^3)$ if for every $\epsilon>0$ there exists $W_1\in L^{3/2}(\R^3)$ such that $\|W-W_1\|_{L^\infty(\R^3)}\le\epsilon$. } with $w$ even, Friesecke
\cite{Fri03} and Lewin \cite{Lewin11} showed that all minimizing sequences are
precompact if and only if
\begin{equation}\label{def:Sigma}
  J^V(N)<\Sigma:=\min_{1\le k\le N}\big\{J^V(N-k)+J^0(k)\big\},
\end{equation}
where $J^V(n)$ denotes the HF ground state energy of $n$ particles (see \eqref{J minimization} below).  In particular, $J^V(N)$ has a minimizer
under the condition \eqref{def:Sigma}.  We now turn to excited states, namely critical points of the HF energy other than minimizers.  Lions \cite{Lio87} first proved that, for $N\le Z$, the HF energy for atoms and molecules has infinitely many critical points, whose energies tend to $0$. Since the HF energy does
not satisfy the Palais--Smale condition on $(-\infty,0)$, the proof relies on
Morse-type information on approximate critical points. More recently, Lewin \cite{Lewin18}
  proved that 
the HF energy satisfies the Palais--Smale
condition on  $[J^V(N),J^V(N-1))$ if $V,w\in L^{3/2}(\mathbb{R}^3)+L^\infty_\epsilon(\mathbb{R}^3)$ with $w$ even and $w\ge 0$. As a consequence, the
min--max levels $c^V_k(N)$ defined below are critical values whenever
$c^V_k(N)<J^V(N-1)$. For atoms and molecules with $N<Z+1$, this inequality is satisfied for
every $k$, and  $c^V_k(N)\to J^V(N-1)$ as $k\to \infty$; see also \cite{Ash21} for the
finiteness of critical values below $J^V(N-1)-\epsilon$. This is the HF analogue of the
Zhislin--Sigalov theorem \cite{Zhi60,ZhiSig65} on the infinitely many
eigenvalues of $H^V(N)$ below its essential spectrum. The assumption $w\ge0$ is used
in the proof of the Palais--Smale condition, and it was pointed out in
\cite[p.~993]{Lewin18} that this condition is expected to hold below the
threshold $\Sigma$ for any $w$, although the proof does not cover that case.  HF models with two-body interactions of no definite sign arise in several contexts, for instance in nuclear physics with effective nucleon--nucleon forces \cite{RinSch80,GogLio86}.
The purpose of this paper is to extend the results of \cite{Lewin18} to interactions $w$ of arbitrary sign. We prove that  the HF energy satisfies the
Palais--Smale condition on  $[J^V(N),\Sigma)$   for all
$V,w\in L^{3/2}(\mathbb{R}^3)+L^\infty_\epsilon(\mathbb{R}^3)$ with $w$ even
(Theorem~\ref{main thm ps}), obtain the existence of critical points at the
min--max levels $c_k^V(N)$   below the threshold $\Sigma$ (Theorem~\ref{thmminmax}), and show
that, for atoms and molecules,  there are infinitely many   critical points for a class of interactions with a
Coulomb-type tail and a small negative part 
 (Theorem~\ref{thmpotential}). 

\subsection{Setting and main results}
We  describe the setting and state our results. As in \cite{Lewin18}, we neglect the spin and work with real-valued functions throughout the paper.
We assume that $V,w\in L^{3/2}(\R^3)+L^\infty_\epsilon(\R^3)$   and that $w$ is even.   
Recall that $\bigwedge_1^N L^2(\mathbb R^3)$ is the space of antisymmetric functions in $L^2(\mathbb R^{3N})$, that is, functions $\Psi\in L^2(\mathbb R^{3N})$ satisfying 
$$
\Psi(x_{\sigma(1)},\cdots,x_{\sigma(N)})=\operatorname{sgn}(\sigma)\,\Psi(x_1,\cdots,x_N)
$$ for every $\sigma\in\mathfrak S_N$, where $\mathfrak S_N$ is the symmetric group of $\{1,\cdots,N\}$ and $\operatorname{sgn}(\sigma)$ is the sign of the permutation  $\sigma$. We set $\bigwedge_1^N H^1(\mathbb R^3):=H^1(\mathbb R^{3N})\cap \bigwedge_1^N L^2(\mathbb R^3)$.

For $\Psi \in  \bigwedge_1^N H^1(\mathbb R^3)$, the $N$-body energy is the quadratic form of the Hamiltonian $H^V(N)$ in \eqref{linear schrodinger operator}, that is,
\[
  \mathcal E^V(\Psi):= \int_{\mathbb R^{3N}}\Big(|\nabla\Psi|^2
   + \Big(\sum_{j=1}^NV(x_j)+\sum_{1\le j<\ell\le N}w(x_j-x_\ell)\Big)|\Psi|^2\Big)dx_1\cdots dx_N.
\]
Under our assumptions on $V$ and $w$, this quadratic form is bounded from below and closed on $\bigwedge_1^N H^1(\mathbb R^3)$ (see \cite[(1.3) and (1.4)]{Lewin18}).
Hence $H^V(N)$ is well defined as the self-adjoint operator on $\bigwedge_1^N L^2(\mathbb{R}^3)$ associated with $\mathcal E^V$. The $N$-body ground state
energy is
\[
  E^V(N):=\inf\sigma\big(H^V(N)\big)=\inf\big\{\mathcal E^V(\Psi):\Psi\in\textstyle\bigwedge_1^N H^1(\mathbb R^3),\ \|\Psi\|_{L^2(\R^{3N})}=1\big\}
\]
 with the convention $E^V(0):=0$.

In Hartree--Fock theory, the $N$-body energy $\mathcal E^V$ is restricted to Slater
determinants of orthonormal orbitals. Let
\[
\mathcal{M}_N
:=\bigl\{
(\varphi_1,\cdots,\varphi_N)\in(H^1(\R^3))^N:
\langle \varphi_j,\varphi_\ell\rangle_{L^2(\R^3)}=\delta_{j\ell}
\text{ for all }1\le j,\ell\le N
\bigr\}
\]
be the set of orthonormal $N$-tuples of orbitals. 
For $\Phi=(\varphi_1,\cdots,\varphi_N)\in\mathcal M_N$, the associated normalized Slater determinant is
\begin{equation}\label{def of psi phi}
  \Psi_\Phi(x_1,\cdots,x_N):=(\varphi_1\wedge\cdots\wedge\varphi_N)(x_1,\cdots,x_N)
  =\frac{1}{\sqrt{N!}}\det\bigl(\varphi_i(x_j)\bigr)_{i,j=1}^N,
\end{equation}
which satisfies $\Psi_\Phi\in\bigwedge_1^N H^1(\mathbb{R}^3)$ and $\|\Psi_\Phi\|_{L^2(\mathbb{R}^{3N})}=1$.  A direct computation (see \cite[(1.8)]{Lewin18}) shows that its energy, called the Hartree--Fock energy, is   
\begin{equation}\label{e and j1}
\mathcal   E^V(\Psi_\Phi)=\sum_{j=1}^N\int_{\R^3}
\bigl(|\nabla \varphi_j|^2+V|\varphi_j|^2\bigr)\,\mathrm{d}x
+\sum_{1\le j<\ell\le N}D(\varphi_j,\varphi_\ell).
\end{equation}
Here, for $u,v\in H^1(\R^3)$, we set
\[
(u\wedge v)(x,y)
:=\frac{1}{\sqrt{2}}\big( u(x)v(y)-u(y)v(x)\big)
\]
and define the pair energy
\begin{equation}\label{def:D}
\begin{aligned}
D(u,v)
 :=\iint_{\R^3\times\R^3}
w(x-y)|(u\wedge v)(x,y)|^2\,\mathrm{d}x\,\mathrm{d}y =\int_{\R^3}(w*u^2)v^2\,\mathrm{d}x
-\int_{\R^3}(w*(uv))uv\,\mathrm{d}x,
\end{aligned}
\end{equation}
where the second equality uses that $w$ is even.   Since the threshold $\Sigma$  in \eqref{def:Sigma}   involves systems with fewer than $N$ particles,  we extend the definitions of $\mathcal M_N$ and of the
Hartree--Fock energy \eqref{e and j1}   to any number $k\ge 1$ of  orbitals. Let
\[
\mathcal{M}_k
:=\bigl\{
(u_1,\cdots,u_k)\in(H^1(\R^3))^k:
\langle u_j,u_\ell\rangle_{L^2(\R^3)}=\delta_{j\ell}
\text{ for all }1\le j,\ell\le k
\bigr\} 
\]
be the set of orthonormal $k$-tuples of orbitals.
For ${\bf u}=(u_1,\cdots,u_k)\in(H^1(\R^3))^k$, we  denote the Hartree--Fock energy  of $k$ particles by
\begin{equation}\label{def:J}
\mathcal  J^V({\bf u})
:=\sum_{j=1}^k\int_{\R^3}
\bigl(|\nabla u_j|^2+V|u_j|^2\bigr)\,\mathrm{d}x
+\sum_{1\le j<\ell\le k}D(u_j,u_\ell).
\end{equation}
We also set $\mathcal J^V := 0$ for the empty tuple ($k=0$).
The Hartree--Fock ground state energy of $k$ particles is
\begin{equation}\label{J minimization}
J^V(k):=\inf_{{\bf u}\in\mathcal{M}_k}\mathcal  J^V({\bf u}) 
\ \text{ for }\  k\ge1,
\end{equation}
with the convention $J^V(0):=0$. In this notation, \eqref{e and j1} reads
\begin{equation}\label{e and j}
\mathcal   E^V(\Psi_\Phi)=\mathcal  J^V(\Phi)\ \ \text{for all }\Phi\in\mathcal M_N.
\end{equation}
The set
\[
  \mathcal M:=\{\Psi_\Phi:\Phi\in\mathcal M_N\}, 
\]
endowed with the topology of $H^1(\mathbb R^{3N})$, is called  the Hartree--Fock manifold. By \eqref{J minimization} and \eqref{e and j}, we have
$$
J^V(N)=\inf_{\Psi\in \mathcal M}\mathcal  E^V(\Psi) \ \text{ and } \ E^V(N)\le J^V(N).
$$  

Sequences in $\mathcal M$ may lose compactness when some of the particles
escape to infinity.  If \(k\) particles escape, then in the limit they feel
neither the external potential \(V\) nor the interaction with the remaining
\(N-k\) particles, and the two groups contribute  at least 
$J^0(k)$ and $J^V(N-k)$ to the energy, respectively
(see Section~\ref{sec:config}). Minimizing over $k$  leads to the Hartree--Fock threshold 
\begin{equation*} 
  \Sigma =\min_{1\le k\le N}\bigl\{J^V(N-k)+J^0(k)\bigr\} 
\end{equation*}
 (see \cite[Theorem 1]{Lewin18}). If $w\ge0$, then $J^0(k)=0$ for all $k$ (see Lemma~\ref{lem:energy}~(ii)),
and since $J^V(n)\le J^V(n-1)$ for all $n\ge1$
(see Lemma~\ref{lem:minimax}), we obtain
$\Sigma=\min_{1\le k\le N}J^V(N-k)=J^V(N-1)$. On the other hand, if $w$ has a negative part, the particles escaping to
infinity may bind together, that is, $J^0(k)<0$ for some $k\ge2$. In this
case, $\Sigma$ may be strictly smaller than $J^V(N-1)$. This is why all values
of $k$ appear in the definition \eqref{def:Sigma} of $\Sigma$. In Hartree--Fock theory, $ \Sigma$
is the analogue of the bottom of the essential spectrum of $H^V(N)$, which is given by the HVZ theorem  (see \cite[(1.5)]{Lewin18}):
\begin{equation*}
\inf\sigma_{\rm ess}\big(H^V(N)\big)=\min_{1\le k\le N}\{E^V(N-k)+E^0(k)\}.
\end{equation*}

 To state the Hartree--Fock equations, we introduce the mean-field operator $h_\Phi$.
For $\Phi=(\varphi_1,\cdots,\varphi_N)\in(H^1(\R^3))^N$ 
and $u,v\in H^1(\R^3)$, let
\begin{equation}\label{def:h}
\langle v,h_\Phi u\rangle:=\int_{\R^3}
\bigl(\nabla u\cdot\nabla v+Vuv\bigr)\,\mathrm{d}x+\sum_{j=1}^N\Bigl[\langle w* \varphi_j^2,uv\rangle_{L^2(\R^3)} -\langle w*(\varphi_ju),\varphi_jv\rangle_{L^2(\R^3)}\Bigr].
\end{equation}
Here and below, $\langle\cdot,\cdot\rangle$ denotes the duality pairing between $H^1(\mathbb{R}^3)$ and $H^{-1}(\mathbb{R}^3)$.
Under our assumptions on $V$ and $w$, the bilinear form on
the right-hand side is bounded and symmetric on $H^1(\R^3)\times H^1(\R^3)$,
and hence this defines  a bounded symmetric linear operator
$h_\Phi:H^1(\R^3)\to H^{-1}(\R^3)$ (see Lemma \ref{bdd sym of mean}), given by
\[
h_\Phi u=\Bigl(-\Delta+V+\sum_{j=1}^N w*\varphi_j^2\Bigr)u-\sum_{j=1}^N\bigl(w*(\varphi_ju)\bigr)\varphi_j.
\] 
\begin{defn}[Palais--Smale sequence]\label{ps seq def}
A sequence $\Phi_n=(\varphi_{1,n},\cdots,\varphi_{N,n})\in\mathcal{M}_N$   is a
 Palais--Smale sequence  for $ \mathcal  J^V$  at level $c\in\R$ with multipliers $\mu_{j,n}\in\R$ if
\[
 \mathcal  J^V(\Phi_n)\to c \ \  \textup{ and } \ \  (h_{\Phi_n}-\mu_{j,n})\varphi_{j,n}\to0\ \ \text{in }H^{-1}(\R^3) \ \text{ for every } \ j=1,\cdots,N,
\]
that is,
\begin{equation*}
 \max_{1\le j\le N}\ \sup_{\psi\in H^1(\R^3),  \|\psi\|_{H^1(\R^3)}\le1}
\Bigl|\langle \psi,h_{\Phi_n} \varphi_{j,n}\rangle-\mu_{j,n}\langle \psi,\varphi_{j,n}\rangle_{L^2(\R^3)}\Bigr|
\to 0 \textup{ as } n\to \infty.
\end{equation*}
\end{defn}
Without loss of generality, we consider only diagonal multipliers in Definition  \ref{ps seq def}. Indeed, after a rotation of the orbitals, every Palais--Smale sequence for
$\mathcal E^V|_{\mathcal M}$ satisfies Definition~\ref{ps seq def}
(see the proof of Theorem~\ref{thmminmax}).
 
Our first result states that the Palais--Smale condition holds below the
threshold \(\Sigma\), without any sign assumption on \(w\). This extends
\cite[Theorem~2]{Lewin18}, where \(w\ge 0\) is assumed.
\begin{thm}\label{main thm ps}
Assume that $N\ge 1$ and that $V,w\in L^{3/2}(\mathbb R^3)+L^\infty_\epsilon(\mathbb R^3)$ are real-valued functions  with $w$ even.  Let $\Phi_n=(\varphi_{1,n},\cdots,\varphi_{N,n})\in\mathcal M_N$ be a Palais--Smale sequence for $ \mathcal  J^V$ at level $c<\Sigma$ with multipliers $\mu_{j,n}$ in the sense of Definition \ref{ps seq def}.
Then up to a subsequence, there exist     $\mu_j\in\R$ and  $\Phi= (\varphi_1,\cdots,\varphi_N)\in\mathcal{M}_N$ such that   
\[
\mu_{j,n}\to \mu_j, \ \ \varphi_{j,n}\to \varphi_j \ \text{strongly in } H^1(\R^3) 
\]
as $n\to \infty$ for $j=1,\cdots, N$. Moreover, $\mathcal  J^V(\Phi)=c $ and $\Phi$ solves the Hartree--Fock equations
\begin{equation}\label{HF}
h_\Phi\varphi_j=\mu_j\varphi_j\ \text{ in }H^{-1}(\mathbb R^3)\qquad\text{for all }1\le j\le N.
\end{equation}
In particular, $\Psi_{\Phi_n}\to\Psi_\Phi$ in $H^1(\mathbb R^{3N})$.
\end{thm}   
\begin{rmk}
Since $\mathcal J^V|_{\mathcal M_N}\ge J^V(N)$, Theorem \ref{main thm ps} is non-trivial only if $J^V(N)<\Sigma$. This is the condition under which all minimizing sequences for $J^V(N)$ are precompact \cite{Fri03,  Lewin11} (see also \cite[Theorem 1]{Lewin18}). Theorem \ref{main thm ps} extends this compactness from minimizing sequences to all Palais--Smale sequences below $\Sigma$.
\end{rmk}
We now turn to the min--max levels. Note that $\mathcal M=-\mathcal M$, since replacing $\varphi_1$ by $-\varphi_1$ changes $\Psi_\Phi$ into
$-\Psi_\Phi$, and that $0\notin\mathcal M$, since $\|\Psi_\Phi\|_{L^2(\mathbb R^{3N})}=1$. Since $\mathcal M=-\mathcal M$, we can consider odd maps into $\mathcal M$. For $k\ge1$, we define the min--max levels
$$c_k^V(N):=\inf_{f\in\Gamma_k}\ \max_{\omega\in\mathbb S^{k-1}}\mathcal E^V(f(\omega)),  $$
where 
$$
\Gamma_k:=\{    f:\mathbb S^{k-1}\to\mathcal M\ \text{continuous and odd}\}.
$$ We have   $\Gamma_k\ne\emptyset$ (see the construction in Lemma \ref{test functions}), and   $c_k^V(N)>-\infty$ by Lemma \ref{lem:energy} (i). 

Recall that $\mathcal M$ is a
smooth submanifold of $\bigwedge_1^N H^1(\mathbb R^3)$, which we endow with the
Riemannian metric induced by $H^1(\mathbb R^{3N})$, and that $\mathcal E^V|_{\mathcal M}$ is of class $C^2$. For $\Phi=(\varphi_1,\cdots,\varphi_N)\in\mathcal M_N$, the tangent space to $\mathcal{M}$ at $\Psi_\Phi$ is  
$$
 T_{\Psi_\Phi}\mathcal M=\operatorname{span}\Big\{\varphi_{i_1}\wedge \cdots \wedge \varphi_{i_{N-1}}\wedge \psi:1\le i_1<\cdots<i_{N-1}\le N, \psi\in H^1(\mathbb R^3), \langle\psi,\varphi_j\rangle_{L^2(\R^3)}=0,\ 1\le j\le N\Big\}
$$
(see \cite[Section~1.2]{Lewin18}).

 Our second result states that $c_k^V(N)$ is a critical value of $\mathcal E^V|_{\mathcal M}$ whenever it lies below the threshold $\Sigma$, and that it is attained by a critical point of Morse index at most $k-1$. It extends \cite[Theorem 4]{Lewin18}   to interactions of arbitrary sign, and it also gives information on the multipliers $\mu_j$ and on the decay of the orbitals.

\begin{thm}\label{thmminmax}
 Let $N\ge 1$ and $k\ge 1$. Assume that $V,w\in L^{3/2}(\mathbb R^3)+L^\infty_\epsilon(\mathbb R^3)$ are real-valued functions with $w$   even. If $
   c_{k}^{V}(N)<\Sigma,
$
   then $c_k^V(N)$ is a critical value of $\mathcal E^V|_{\mathcal M}$. More precisely, there exist   $\Phi=(\varphi_1,\cdots,\varphi_N)\in\mathcal M_N$ and $\mu_1,\cdots,\mu_N\in\mathbb{R}$ such that $\Psi_\Phi$ is a critical point of $\mathcal E^V|_{\mathcal M}$ with $\mathcal E^V(\Psi_\Phi)=c_k^V(N)$, the Morse index of $\mathcal E^V|_{\mathcal M}$ at $\Psi_\Phi$ is  at most $k-1$, and $\Phi$ solves the Hartree--Fock equations \eqref{HF}. Moreover, the following hold.
   \begin{enumerate}[(i)]
    \item For every $1\le j\le N$, 
    \begin{align*}
\mu_j<0 \ \ \text{ and } \ \   \mu_j\le\lambda_{N+k-1}(h_\Phi^{(j)}),
    \end{align*}
 where    
$$
\lambda_{N+k-1}(h_\Phi^{(j)}):=\inf_{\substack{W\subset H^1(\R^3)\\ \text{dim}(W)=N+k-1}}\max_{\substack{u\in W\\ \|u\|_{L^2(\R^3)}=1}}\langle u, h_\Phi^{(j)}u\rangle
$$ denotes the $(N+k-1)$-th min--max value of 
\begin{equation}\label{h phi j}
h_\Phi^{(j)}u:=\Bigl(-\Delta+V+\sum_{\substack{i=1\\i\neq j}}^N w*\varphi_i^2\Bigr)u-\sum_{\substack{i=1\\i\neq j}}^N\bigl(w*(\varphi_iu)\bigr)\varphi_i.
\end{equation}
    \item For all $1\leq j\leq N$, 
$$
e^{a|x|}\varphi_{j},\ e^{a|x|}\nabla \varphi_{j}\in L^{2}(\R^{3}),
$$  where $a=\frac{1}{2}\sqrt{\min_{1\le i\le N}(-\mu_{i})}>0$. Moreover, if $V\in L^p(\mathbb{R}^3)+L^\infty_\epsilon(\mathbb{R}^3)$ for some $p>3/2$, then there exists $C>0$ such that 
$$
|\varphi_j(x)|\le Ce^{-a|x|} \ \text{ for a.e. }\  x\in\mathbb{R}^3\ \text{ and all }\ 1\le j\le N.
$$
   \end{enumerate}
\end{thm}
\begin{rmk}
If $k=1$, then $c_1^V(N)=J^V(N)$ (see Lemma \ref{lem:minimax}), and Theorem~\ref{thmminmax} gives a
Hartree--Fock ground state under the condition $J^V(N)<\Sigma$. For $k\ge2$, the critical points given by Theorem \ref{thmminmax} are Hartree--Fock excited states.
\end{rmk}
\begin{rmk}
Let $\Phi$ and $\mu_j$ be as in Theorem~\ref{thmminmax}. Since 
\[
h_\Phi u=h_\Phi^{(j)}u+(w*\varphi_j^2)\,u-\bigl(w*(\varphi_ju)\bigr)\varphi_j \ \text{ for all }\ u\in H^1(\R^3),
\]
taking $u=\varphi_j$ and using \eqref{HF}, we obtain $h_\Phi^{(j)}\varphi_j=h_\Phi\varphi_j=\mu_j\varphi_j$, that is,
$\mu_j$ is an eigenvalue of $h_\Phi^{(j)}$. Since $\sigma_{\rm ess}(h_\Phi^{(j)})=[0,\infty)$  (see \cite[Section XIII.4]{ReeSim78})  and $\mu_j<0$, Theorem~\ref{thmminmax} (i) implies
that $\mu_j$ is one of the $N+k-1$ lowest eigenvalues of $h_\Phi^{(j)}$,
counted with multiplicity. Moreover, if $w\ge0$, then
$\langle u,h_\Phi u\rangle-\langle u,h_\Phi^{(j)}u\rangle=D(\varphi_j,u)\ge0$ for all $u\in H^1(\mathbb R^3)$, 
hence $\lambda_{N+k-1}(h_\Phi^{(j)})\le\lambda_{N+k-1}(h_\Phi)$, and Theorem~\ref{thmminmax} (i) implies
the bound $\mu_j\le\lambda_{N+k-1}(h_\Phi)$ of \cite[Theorem~4]{Lewin18}.
\end{rmk}

Theorem \ref{thmminmax} requires the condition $c_k^V(N)<\Sigma$. Our third
result shows that this condition holds for all $k\ge1$ when $V$ is the Coulomb
potential of a molecule and the interaction $w$ is bounded above by $c/|x|$ at
infinity for some constant $c\ge 0$ and has a small negative part. It extends
\cite[Theorem~5]{Lewin18}, which   treats the Coulomb case $w(x)=1/|x|$.
\begin{thm}\label{thmpotential}
Assume that $N\ge1$, $M\ge1$, $z_m>0$ and $R_m\in\mathbb R^3$ for $1\le m\le M$. Let 
$$
Z=\sum_{m=1}^Mz_m, \ \ \ V(x)=-\sum_{m=1}^M\frac{z_m}{|x-R_m|}
$$ 
and $w\in L^{3/2}(\mathbb R^3)+L^\infty_\epsilon(\mathbb R^3)$ be even with
$$
   \lim_{R\to\infty}\big\|\big(|x|\,w(x)-c\big)_+\big\|_{L^\infty(\mathbb{R}^3\setminus B(0,R))}=0 \ \text{ and }\ (N-1)\,S\,\|w_-\|_{L^{3/2}(\mathbb R^3)}\le1$$
for some $c\ge0$, where $S$ is the Sobolev constant defined in \eqref{sobolev const} below, $u_+:=\max\{0,u\}$ and $u_-:=\max\{0,-u\}$. If $c\,(N-1)< Z$, then
$$  c_k^V(N)<\Sigma=J^V(N-1)\quad\text{for all }k\ge1.$$
Consequently,  $\mathcal E^V|_{\mathcal{M}}$ has infinitely many critical points, whose energies $c_k^V(N)$ lie in  $[J^V(N),\Sigma)$ and converge to $\Sigma$ as $k\to\infty$.
\end{thm} 
\begin{rmk}
The smallness condition on $w_-$ ensures that $J^0(k)=0$ for $1\le k\le N$
(see Lemma~\ref{lem:energy} (ii)). Hence $\Sigma=J^V(N-1)$, so that the threshold corresponds to
the escape of a single particle. The condition on the tail of $w$ implies
that a particle far away from the other $N-1$ feels, at leading order, the
attractive Coulomb potential 
$$
-\frac{ Z-c(N-1) }{|x|} \ \text{ with }\  Z=\sum_{m=1}^M z_m.
$$
Since $c(N-1)<Z$, this potential is attractive; it binds the outer particle to the molecule and prevents it from escaping to infinity. A sign-changing example is the Coulomb interaction with an attractive Yukawa term, $w(x)=|x|^{-1}-a\,|x|^{-1}e^{-|x|}$, where $a>1$ is close to $1$. 
\end{rmk} 

\subsection{Strategy of the proof}
We only describe the proof of the Palais--Smale condition
(Theorem~\ref{main thm ps}), which is the main step. Let $\Phi_n=(\varphi_{1,n},\cdots,\varphi_{N,n})\in\mathcal M_N$ be a
Palais--Smale sequence at level $c<\Sigma$ with
$\varphi_{j,n}\rightharpoonup\varphi_j$ weakly in $H^1(\R^3)$. We write
\[
\varphi_{j,n}=\sqrt{a_j}\,\eta_j+\sqrt{b_j}\,\xi_{j,n},\qquad
a_j=\|\varphi_j\|_{L^2(\R^3)}^2,\quad b_j=1-a_j,
\]
where $\eta_j=a_j^{-1/2}\varphi_j$ is the normalized weak limit and $\xi_{j,n}=b_j^{-1/2}(\varphi_{j,n}-\varphi_j)\rightharpoonup0$ is
the normalized remainder (see  \eqref{def of eta and xi} and \eqref{superpos} for the
  definitions).
To obtain the compactness, we have to show that $b_j=0$ for all $j$.
The first step is a lower bound on the energy. Inserting this decomposition into $\mathcal J^V(\Phi_n)$ and using $\xi_{j,n}\rightharpoonup0$, we can write the energy as an average over $2^N$ configurations,   that is,
$$\mathcal J^V(\Phi_n)=\sum_{I\subset\{1,\cdots,N\}}q_I\,E_{I,n}+o(1),
$$
where
$$
q_I:=\prod_{j\in I}a_j\prod_{j\notin I}b_j\qquad\text{and}\qquad E_{I,n}:=\mathcal J^V\big((\eta_j)_{j\in I}\big)+\mathcal J^0\big((\xi_{j,n})_{j\notin I}\big).
$$
Here $I$ denotes the set of particles that remain localized, and its
complement is the set of particles that escape to infinity.
The number $q_I$ is the weight of this configuration, and $E_{I,n}$ is its
energy (see Definition \ref{confi weight and energy}).
If $k\ge1$ particles escape in the configuration $I$, then
$E_{I,n}\ge J^V(N-k)+J^0(k)-o(1)\ge\Sigma-o(1)$.  This yields the lower bound
\cite[(2.2)]{Lewin18} (see Corollary \ref{lower bdd of hf energy for any weak conv seq}).
However, this lower bound is not sufficient, because the configuration in which all particles
stay may have energy below $c$. The second step uses the Euler--Lagrange equations.
The weak limit $\varphi_j$ solves the Hartree--Fock equation with multiplier
$\mu_j$. Comparing this equation with the one for $\varphi_{j,n}$, we find that
the part that stays and the part that escapes satisfy identities with the same
multiplier $\mu_j$  (see Lemma \ref{lem:pieces}). It follows that, if $b_{j_0}>0$, the configurations where particle $j_0$ stays have the same average energy as the configurations where it escapes. The latter have energy at least $\Sigma-o(1)$ by the first step.
Therefore $\mathcal J^V(\Phi_n)\ge\Sigma-o(1)$, which contradicts $c<\Sigma$.

\subsection{Organization of the paper.}
Section~\ref{premilinaries} collects preliminary estimates. In Section~\ref{sec:config} we study
weakly convergent sequences and prove the lower bound. Section~\ref{proof of thm1} proves Theorem~\ref{main thm ps}, and Section~\ref{section proof of thm 1.4} proves Theorems~\ref{thmminmax}
and~\ref{thmpotential}. The exponential decay of the
orbitals is proved in the appendix.

\subsection{Notation} Let $S>0$ denote the optimal constant in the Sobolev inequality
\[
\|u\|_{L^6(\R^3)}^2\le S\,\|\nabla u\|_{L^2(\R^3)}^2
\qquad\text{for all }u\in H^1(\R^3),
\]
that is,
\begin{equation}\label{sobolev const}
S^{-1}=\inf\Big\{\frac{\|\nabla u\|_{L^2(\R^3)}^2}{\|u\|_{L^6(\R^3)}^2}:\
u\in H^1(\R^3)\setminus\{0\}\Big\}=3\Big(\frac{\pi}{2}\Big)^{4/3},
\end{equation}  and we set 
$$
[N]:=\{1,\cdots,N\}, \ u_+:=\max\{0,u\} \ \text{ and }\ u_-:=\max\{0,-u\}.
$$
 We write   
$$
\langle u,v\rangle_{L^2(\R^3)}:=\int_{\R^3}uv\,dx
$$ whenever the integral makes sense, and $\langle\cdot,\cdot\rangle$   for the duality pairing between $H^1(\R^3)$ and $H^{-1}(\R^3)$,   which   coincides with $\langle\cdot,\cdot\rangle_{L^2(\R^3)}$ on $H^1(\R^3)\times L^2(\R^3)$.  Since all functions are real-valued, $L^2(\mathbb{R}^3)$, $H^1(\mathbb{R}^3)$ and $H^{-1}(\mathbb{R}^3)$ denote the corresponding spaces of real-valued functions and distributions.

\section{\bf Preliminaries}\label{premilinaries}
In this section, we collect the preliminary results used throughout the paper. 
We begin with some estimates and weak convergence properties for
potentials in  $L^{3/2}(\R^3)+L^\infty_\epsilon(\R^3)$.
\begin{lem}\label{lem:L32Le}
    Let $\phi,\psi\in H^{1}(\R^{3})$ and $W\in L^{3/2}(\R^{3})+L^{\infty}_{\e}(\R^{3})$. Then the following hold: 
\begin{enumerate}[(i)]
\item  $W*(\psi\phi)\in L^{3/2}(\R^{3})+L^{\infty}_{\e}(\R^{3})$. Moreover, for every $\delta>0$, there exists a constant $C_{W,\delta}>0$ depending only on $W$ and  $\delta$ such that
\begin{align*}
     |(W*(\psi\phi))(x)|\leq \delta \|\nabla \phi\|_{L^{2}(\R^{3})}\|\nabla \psi\|_{L^{2}(\R^{3})} +C_{W,\delta} \|\phi\|_{L^{2}(\R^{3})} \|\psi\|_{L^{2}(\R^{3})}   \ \textup{ for }\ x\in \R^3.
\end{align*}
\item  If $g_{n}\rightharpoonup 0$ weakly in $L^{3}(\R^{3})$ and $\sup_{n}\|g_{n}\|_{L^{1}(\R^{3})}<\infty$, then $$
\lim_{n\to \infty}\int_{\R^{3}} Wg_{n}dx=0.
$$
Moreover, if $f_{n}\rightharpoonup 0$ weakly in $H^{1}(\R^{3})$, then $$
\lim_{n\to \infty}\int_{\R^{3}} W|f_{n}|^{2}dx= 0\ \text{ and }\ \lim_{n\to \infty}\int_{\R^{3}} W\phi f_{n}dx= 0.
$$ 
\item if $g\in L^{p}(\R^{3})$ for some  $6/5\leq p\leq 2$,  $f_{n}\rightharpoonup 0$ weakly in $H^{1}(\R^{3})$, and $h_{n}$ satisfies $\sup_{n}\|h_{n}\|_{L^{\infty}(\R^{3})}<\infty$, then 
$$
\lim_{n\to \infty}\int_{\R^{3}}h_{n}f_{n} g dx= 0.
$$ 
\end{enumerate}
\end{lem}
\begin{proof}
{\bf (i)}. Note that since $W\in L^{3/2}(\R^{3})+L^{\infty}_{\e}(\R^{3})$, for every $\e>0$, there exist $W_{1}\in L^{3/2}(\R^{3})$ and $W_{2}\in L^{\infty}(\R^{3})$ such that $W=W_{1}+W_{2}$ and $\|W_{2}\|_{L^{\infty}(\R^{3})}\leq \e$. Then by Young's  inequality and H\"older's inequality,
$$ 
     \|W_{1}*(\phi\psi)\|_{L^{3/2}(\R^{3})}\leq \|W_{1}\|_{L^{3/2}(\R^{3})} \|\phi\psi\|_{L^{1}(\R^{3})}\le \|W_{1}\|_{L^{3/2}(\R^{3})} \|\phi\|_{L^{2}(\R^{3})}\|\psi\|_{L^{2}(\R^{3})}  
$$
    and
    $$ |W_{2}*(\phi\psi)|\leq \|W_{2}\|_{L^{\infty}(\R^{3})} \|\phi\psi\|_{L^{1}(\R^{3})}\le \e   \|\phi\|_{L^{2}(\R^{3})}\|\psi\|_{L^{2}(\R^{3})},
$$
which implies that
$W*(\phi\psi)\in L^{3/2}(\R^{3})+L^{\infty}_{\e}(\R^{3})$. 
Moreover,    for every $M\geq 1$ and $\phi, \psi\in H^{1}(\R^{3})$, by H\"older's inequality, 
\begin{align*}
    |W*(\phi\psi)|&\leq |W_{1}1_{\{|W_{1}|>M\}}*(\phi\psi)|+  |(W_{1}1_{\{|W_{1}|\leq M\}}+W_{2})*(\phi\psi)|\\&\leq \|W_{1}1_{\{|W_{1}|>M\}}\|_{L^{3/2}(\R^{3})}\|\phi\|_{L^{6}(\R^{3})}\|\psi\|_{L^{6}(\R^{3})} +(M+\|W_{2}\|_{L^{\infty}(\R^{3})})\|\phi\|_{L^{2}(\R^{3})}\|\psi\|_{L^{2}(\R^{3})}.
\end{align*}
Since $\|W_{1}1_{\{|W_{1}|>M\}}\|_{L^{3/2}(\R^{3})}\to 0$ as $M\to\infty$  and  $\|\phi\|_{L^{6}(\R^{3})}^{2}\leq S\|\nabla \phi\|_{L^{2}(\R^{3})}^{2}$, for every $\delta>0$, there exists $C_{W,\delta}>0$ such that
\begin{align*}
    |W*(\phi \psi)|\leq \delta\|\nabla \phi\|_{L^{2}(\R^{3})}\|\nabla \psi\|_{L^{2}(\R^{3})}+  C_{W,\delta} \|\phi\|_{L^{2}(\R^{3})}\|\psi\|_{L^{2}(\R^{3})},
\end{align*}
where $C_{W,\delta}>0$ is a constant depending only on $W$ and $\delta$.

\noindent{\bf  (ii)}. Since $W_{1}\in L^{3/2}(\R^{3})$ and $g_{n}\rightharpoonup 0$ weakly in $L^{3}(\R^{3})$, for every $\e>0$,
    \begin{align*}
\limsup_{n\to\infty}\Big|\int_{\R^{3}}Wg_{n}dx\Big|\leq \limsup_{n\to\infty}\Big(\Big|\int_{\R^{3}}W_{1}g_{n}dx\Big|+\Big|\int_{\R^{3}}W_{2}g_{n}dx\Big|\Big) \leq \e\sup_{n}\|g_{n}\|_{L^{1}(\R^{3})}.
\end{align*}
Letting $\e\to 0$, we conclude that $\int_{\R^{3}}Wg_{n}dx\to 0$ as $n\to\infty$.

Next, we assume that $f_{n}\rightharpoonup 0$ weakly in $H^{1}(\R^{3})$. From this and the Rellich--Kondrachov 
Theorem, we have $f_n\to 0$ in $L^2_{loc}(\R^3)$  so that $\int_{\R^3} \psi f_n^2\,dx\to0$ for every $\psi\in C_c(\R^3)$.
From this and the fact that $|f_{n}|^2$ is uniformly bounded in $L^{3}(\R^{3})$, it follows that  $|f_n|^2\rightharpoonup 0$ weakly in $L^{3}(\R^{3})$.
Now for $\e>0$,  write $W=W_1+W_2$ with $W_1\in L^{3/2}(\R^3)$ and $\|W_2\|_{L^\infty(\R^3)}\le\e$. Then since $W_1\in L^{3/2}(\R^3)=(L^3(\R^3))'$ and $\sup_{n}\|f_{n}\|_{L^{2}(\R^{3})}<\infty$, we see that 
\begin{align*}
    \Big|\int_{\R^{3}} Wf_{n}^{2}dx\Big|\leq \Big|\int_{\R^{3}} W_{1}f_{n}^{2}dx\Big|+\Big|\int_{\R^{3}} W_{2}f_{n}^{2}dx\Big|\leq o_n(1)+\|W_{2}\|_{L^{\infty}(\R^{3})}\|f_{n}\|_{L^{2}(\R^{3})}^{2}\le o_n(1)+C\epsilon,
\end{align*}
which implies that  $\lim_{n\to \infty}\Big|\int_{\R^{3}} Wf_{n}^{2}dx\Big|=0$. 
On the other hand, if $\phi\in H^{1}(\R^{3})$, then 
$$
\|\phi f_{n}\|_{L^3(\R^3)}\le \|\phi\|_{L^6(\R^3)}\|f_n\|_{L^6(\R^3)}\le C.
$$
From this and the fact that  $f_n\to 0$ in $L^2_{loc}(\R^3)$, we have  $\phi f_{n}\rightharpoonup 0$  weakly in $L^{3}(\R^{3})$. Thus, the same argument as above gives  $\int_{\R^{3}} W\phi f_{n}dx\to 0$ as $n\to\infty$.  

\noindent{\bf (iii)}. Let $p'\in[2,6]$ be the conjugate exponent of $p$.  Since $f_{n}\rightharpoonup 0$ weakly in $H^{1}(\R^{3})$, by the Rellich--Kondrachov 
Theorem, we have $f_n\to 0$ in $L^2_{loc}(\R^3)$  so that $\int_{\R^3} f_n h_n\psi \,dx\to0$, where $\psi\in C_c(\R^3)$.
By the Sobolev embedding, 
    $f_{n}$ is uniformly bounded in $L^{p'}(\R^{3})$ for $2\leq p'\leq 6$. Then $f_{n}h_{n}$ is uniformly bounded in $L^{p'}(\R^3)$, and thus $f_{n}h_{n}\rightharpoonup 0$  weakly in $L^{p'}(\R^3)$, which is the claim. 
\end{proof}

We next bound the pair energy  and show that it is Lipschitz continuous with respect to the $L^2(\R^3)$ norm on bounded subsets of $H^1(\mathbb{R}^3)$.
\begin{lem}\label{lem:D}
Let $u,u',v,v'\in H^1(\R^3)$. Then for every $\delta>0$, there exists $C_{\delta}>0$ depending only on $w$ and  $\delta$ such that
$$
|D(u,v)|\le (\|v\|_{L^{2}(\R^{3})}^{2}+\|u\|_{L^{2}(\R^{3})}\|v\|_{L^{2}(\R^{3})})\Big(\delta(\|\nabla u\|_{L^{2}(\R^{3})}^{2}+\|\nabla v\|_{L^{2}(\R^{3})}^{2})+C_{\delta}(\|u\|_{L^{2}(\R^{3})}^{2}+\|v\|_{L^{2}(\R^{3})}^{2})\Big).
$$
Moreover, we have   
\begin{align*}
    |D(u,v)-D(u',v')|\leq C_0(\|u-u'\|_{L^{2}(\R^{3})}+\|v-v'\|_{L^{2}(\R^{3})}),
\end{align*}
where   $C_0>0$ is a constant depending only on $w$, $\|u\|_{H^1(\R^3)},\|u'\|_{H^1(\R^3)},\|v\|_{H^1(\R^3)}$ and $\|v'\|_{H^1(\R^3)}$.
\end{lem}
\begin{proof}
By \eqref{def:D} and Lemma \ref{lem:L32Le} (i), we have
\begin{align*}
    |D(u,v)|&\leq \|v^{2}\|_{L^{1}(\R^{3})}\|w*(u^{2})\|_{L^{\infty}(\R^{3})}+\|uv\|_{L^{1}(\R^{3})}\|w*(uv)\|_{L^{\infty}(\R^{3})}\\&\leq (\|v\|_{L^{2}(\R^{3})}^{2}+\|u\|_{L^{2}(\R^{3})}\|v\|_{L^{2}(\R^{3})})\Big(\delta(\|\nabla u\|_{L^{2}(\R^{3})}^{2}+\|\nabla v\|_{L^{2}(\R^{3})}^{2})+C_{\delta}(\|u\|_{L^{2}(\R^{3})}^{2}+\|v\|_{L^{2}(\R^{3})}^{2})\Big).
\end{align*}

Here and in the rest of the proof, $C_0$ denotes a positive constant depending only on $w$, $\|u\|_{H^1(\R^3)}$, $\|u'\|_{H^1(\R^3)}$, $\|v\|_{H^1(\R^3)}$, $\|v'\|_{H^1(\R^3)}$, whose value may change from line to line. We note that 
\begin{equation}\label{convlution w is even}
\langle w*u,v\rangle_{L^{2}(\R^{3})}=\langle u,w*v\rangle_{L^{2}(\R^{3})}
\end{equation} 
by Fubini’s theorem, since $w$ is even.
Moreover,
    \begin{align*}
\langle w*u^{2},v^{2}\rangle_{L^{2}(\R^{3})}-\langle w*(u')^{2},(v')^{2}\rangle_{L^{2}(\R^{3})}=\langle w*(u^{2}-(u')^{2}),v^{2}\rangle_{L^{2}(\R^{3})}+\langle w*(u')^{2},v^{2}-(v')^{2}\rangle_{L^{2}(\R^{3})}.
 \end{align*}
By  \eqref{convlution w is even}, Lemma \ref{lem:L32Le} (i) and H\"older's inequality,  we see that
    \begin{align*}
        |\langle w*(u^{2}-(u')^{2}),v^{2}\rangle_{L^{2}(\R^{3})}|&\leq\|w*v^{2}\|_{L^{\infty}(\R^{3})}\|u^{2}-(u')^{2}\|_{L^{1}(\R^{3})}\\&\leq \|w*v^{2}\|_{L^{\infty}(\R^{3})} \|u+u'\|_{L^{2}(\R^{3})}\|u-u'\|_{L^{2}(\R^{3})}\leq C_0\|u-u'\|_{L^{2}(\R^{3})}
    \end{align*}
and
    \begin{align*}
        |\langle w* (u')^{2},v^{2}-(v')^{2}\rangle_{L^{2}(\R^{3})}|\leq \|w*(u')^{2}\|_{L^{\infty}(\R^{3})}\|v^{2}-(v')^{2}\|_{L^{1}(\R^{3})}\leq C_0\|v-v'\|_{L^{2}(\R^{3})}.
    \end{align*}
Therefore it holds  that
\begin{equation}\label{direct}
    \begin{aligned}
        |\langle w*u^{2},v^{2}\rangle_{L^{2}(\R^{3})}-\langle w*(u')^{2},(v')^{2}\rangle_{L^{2}(\R^{3})}|\leq C_0(\|u-u'\|_{L^{2}(\R^{3})}+\|v-v'\|_{L^{2}(\R^{3})}). 
    \end{aligned}
    \end{equation}
     On the other hand, we note that
    \begin{align*}
       \langle w* (uv),uv\rangle_{L^{2}(\R^{3})}-\langle w* (u'v'),u'v'\rangle_{L^{2}(\R^{3})}=&\langle w* (uv-u'v'),uv\rangle_{L^{2}(\R^{3})}+ \langle w* (u'v'),(uv-u'v')\rangle_{L^{2}(\R^{3})}.
    \end{align*}
Since $uv-u'v'=(u-u')v+(v-v')u'$, by H\"older's inequality,
\begin{align*}
    \|uv-u'v'\|_{L^{1}(\R^{3})}\leq \|v\|_{L^{2}(\R^{3})}\|u-u'\|_{L^{2}(\R^{3})}+ \|u'\|_{L^{2}(\R^{3})}\|v-v'\|_{L^{2}(\R^{3})}.
\end{align*}
Then by \eqref{convlution w is even} and Lemma \ref{lem:L32Le} (i), we have
\begin{align*}
    |\langle w* (uv-u'v'),uv\rangle_{L^{2}(\R^{3})}|&\leq \|w*uv\|_{L^{\infty}(\R^{3})}\|uv-u'v'\|_{L^{1}(\R^{3})} \leq C_0(\|u-u'\|_{L^{2}(\R^{3})}+\|v-v'\|_{L^{2}(\R^{3})})
\end{align*}
and
\begin{align*}
    |\langle w* (u'v'),(uv-u'v')\rangle_{L^{2}(\R^{3})}|&\leq \|w*(u'v')\|_{L^{\infty}(\R^{3})}\|uv-u'v'\|_{L^{1}(\R^{3})} \\
    &\leq C_0(\|u-u'\|_{L^{2}(\R^{3})}+\|v-v'\|_{L^{2}(\R^{3})}).
\end{align*}
Combining these results, we have 
\begin{equation}\label{exchange}
\begin{aligned}
   | \langle w* (uv),uv\rangle_{L^{2}(\R^{3})}-\langle w* (u'v'),u'v'\rangle_{L^{2}(\R^{3})}|\leq C_0(\|u-u'\|_{L^{2}(\R^{3})}+\|v-v'\|_{L^{2}(\R^{3})}).
\end{aligned}
\end{equation}
Therefore by \eqref{def:D}, \eqref{direct} and \eqref{exchange},
\begin{align*}
    |D(u,v)-D(u',v')|\leq C_0(\|u-u'\|_{L^{2}(\R^{3})}+\|v-v'\|_{L^{2}(\R^{3})}).
\end{align*}
\end{proof}

The following lemma provides the   splitting estimates for the one-body and
pair energies. These estimates are the main ingredients in the energy expansions
used in Sections \ref{sec:config} and \ref{proof of thm1}.
\begin{lem}\label{lem:split}
Let $\phi,\phi'\in H^1(\R^3)$  and $f_n\rightharpoonup0$, $f_n'\rightharpoonup0$ weakly in
$H^1(\R^3)$. Then  the following hold:
\begin{enumerate}[(i)]
\item $\langle \phi+f_n,(-\Delta+V)(\phi+f_n)\rangle=\langle \phi,(-\Delta+V)\phi\rangle+\|\nabla f_n\|_{L^2(\R^3)}^2+o_n(1)$;
\item$D(\phi+f_n,\phi'+f_n')=D(\phi,\phi')+D(f_n,f_n')+o_n(1)$.
\end{enumerate}
In particular, $D(\phi,f_n')\to0$ as $n\to \infty$.
\end{lem}
\begin{proof}
\noindent{\bf (i)}.   By Lemma \ref{lem:L32Le} (ii), we have $\int_{\R^{3}} Vf_{n}^{2}dx\to 0$ and $\int_{\R^{3}}V\phi f_{n} dx\to 0$. Thus since $f_{n}\rightharpoonup 0$ weakly in $H^{1}(\R^{3})$, we obtain
\begin{align*}
    \langle \phi+f_n,(-\Delta+V)(\phi+f_n)\rangle&=\langle \phi,(-\Delta+V)\phi\rangle+\langle f_n,(-\Delta +V)f_n\rangle +2\langle f_n,(-\Delta+V)\phi\rangle\\&=\langle \phi,(-\Delta+V)\phi\rangle+\|\nabla f_n\|_{L^2(\R^3)}^2+o_{n}(1).
\end{align*}

\noindent{\bf (ii)}. Note that by \eqref{def:D},
\begin{align*}
D(\phi+f_{n},\phi'+f_{n}')=\langle w*(\phi+f_{n})^{2},(\phi'+f_{n}')^{2}\rangle_{L^{2}(\R^{3})}-\big\langle w*\big((\phi+f_{n})(\phi'+f_{n}')\big),(\phi+f_{n})(\phi'+f_{n}')\big\rangle_{L^{2}(\R^{3})}.
\end{align*} Throughout the proof we use that 
\begin{equation*} 
\langle w*u,v\rangle_{L^{2}(\R^{3})}=\langle u,w*v\rangle_{L^{2}(\R^{3})}
\end{equation*} 
(see \eqref{convlution w is even}).
Expanding the direct term,  
\begin{align*}
    \langle w*(\phi+f_{n})^{2},(\phi'+f_{n}')^{2}\rangle_{L^{2}(\R^{3})}  =\langle w*\phi^{2},(\phi')^{2}\rangle_{L^{2}(\R^{3})}+\langle w*(f_{n})^{2},(f'_{n})^{2}\rangle_{L^{2}(\R^{3})}+D_{n,1}+D_{n,2},
\end{align*}
where
\begin{align*}
    &D_{n,1}:=\langle w*\phi^{2},(f_{n}')^{2}\rangle_{L^{2}(\R^{3})}+\langle w*(f_{n})^{2},(\phi')^{2}\rangle_{L^{2}(\R^{3})},\\
    &D_{n,2}:=2\Big(\langle w*\phi^{2},\phi'f_{n}'\rangle_{L^{2}(\R^{3})}+\langle w*(\phi f_{n}),(\phi'+f_{n}')^{2}\rangle_{L^{2}(\R^{3})}+\langle w*(f_{n})^{2},\phi'f_{n}'\rangle_{L^{2}(\R^{3})}\Big).
\end{align*}
By \eqref{convlution w is even} and Lemma \ref{lem:L32Le} (i) and (ii), it holds that $w*\phi^{2},w*(\phi')^{2}\in L^{3/2}(\R^{3})+L^{\infty}_{\e}(\R^{3})$ and 
\begin{align*}
   D_{n,1}= \langle w*\phi^{2},(f_{n}')^{2}\rangle_{L^{2}(\R^{3})}+\langle w*(\phi')^{2}, (f_{n})^{2}\rangle_{L^{2}(\R^{3})}=o_{n}(1).
\end{align*}
Moreover, since $(f_n)$ and $(f_n')$ are bounded in $H^1(\mathbb R^3)$, Lemma  \ref{lem:L32Le} (i) shows that  the  $L^{\infty}(\R^3)$-norms of  $w*(\phi^{2}+(f_{n})^{2})$ and $w*(\phi'+f_{n}')^{2}$ are uniformly bounded in $n$. Combining these results with \eqref{convlution w is even} and Lemma \ref{lem:L32Le} (iii), we have
\begin{align*}
    D_{n,2}=2\big\langle \big(w*(\phi^{2}+(f_{n})^{2})\big)f_{n}',\phi'\big\rangle_{L^{2}(\R^{3})}+2\big\langle \big(w*(\phi'+f_{n}')^{2}\big)f_{n},\phi\big\rangle_{L^{2}(\R^{3})}=o_{n}(1).
\end{align*}
Then we see that
\begin{align}\label{uuvvrel}
    \langle w*(\phi+f_{n})^{2},(\phi'+f_{n}')^{2}\rangle_{L^{2}(\R^{3})}=\langle w*\phi^{2},(\phi')^{2}\rangle_{L^{2}(\R^{3})}+\langle w*(f_{n})^{2},(f_{n}')^{2}\rangle_{L^{2}(\R^{3})}+o_{n}(1).
\end{align}
For the exchange term,  combining \eqref{convlution w is even} and \eqref{uuvvrel} with the polarization identity 
$$
(\phi+f_{n})(\phi'+f_{n}')=\frac{1}{4}\Big((\phi+\phi'+f_{n}+f_{n}')^{2}-(\phi-\phi'+f_{n}-f_{n}')^{2}\Big),
$$
we obtain
\begin{align*}
    &16\big\langle w*\big((\phi+f_{n})(\phi'+f_{n}')\big),(\phi+f_{n})(\phi'+f_{n}')\big\rangle_{L^{2}(\R^{3})}\\&=\Big(\langle w*(\phi+\phi'+f_{n}+f_{n}')^{2},(\phi+\phi'+f_{n}+f_{n}')^{2}\rangle_{L^{2}(\R^{3})}\\
    &\quad +\langle w*(\phi-\phi'+f_{n}-f_{n}')^{2},(\phi-\phi'+f_{n}-f_{n}')^{2}\rangle_{L^{2}(\R^{3})}\\&\quad-2\langle w*(\phi+\phi'+f_{n}+f_{n}')^{2},(\phi-\phi'+f_{n}-f_{n}')^{2}\rangle_{L^{2}(\R^{3})}\Big)\\&=\Big(\langle w*(\phi+\phi')^{2},(\phi+\phi')^{2}\rangle_{L^{2}(\R^{3})}+\langle w*(\phi-\phi')^{2},(\phi-\phi')^{2}\rangle_{L^{2}(\R^{3})}\\&\quad\quad-2\langle w*(\phi+\phi')^{2},(\phi-\phi')^{2}\rangle_{L^{2}(\R^{3})}+\langle w*(f_{n}+f_{n}')^{2},(f_{n}+f_{n}')^{2}\rangle_{L^{2}(\R^{3})}\\&\quad\quad+\langle w*(f_{n}-f_{n}')^{2},(f_{n}-f_{n}')^{2}\rangle_{L^{2}(\R^{3})}-2\langle w*(f_{n}+f_{n}')^{2},(f_{n}-f_{n}')^{2}\rangle_{L^{2}(\R^{3})}\Big)+o_{n}(1)\\&= 16\Big(\langle w*(\phi\phi'),(\phi\phi')\rangle_{L^{2}(\R^{3})}+\langle w*(f_{n}f_{n}'),(f_{n}f_{n}')\rangle_{L^{2}(\R^{3})}\Big)+o_{n}(1).
\end{align*}
Hence, $D(\phi+f_{n},\phi'+f_{n}')=D(\phi,\phi')+D(f_{n},f_{n}')+o_{n}(1)$.  Finally, taking   $f_n\equiv0$ and $\phi'\equiv 0$ in (ii) and using $D(\phi,\phi')=D(f_n,f_n')=0$, we obtain $ D(\phi,f_n')=o_n(1)$.
\end{proof}

We now apply these estimates to the Hartree--Fock energy to obtain the basic
energy bounds needed below. We also use a scaling argument and the Sobolev
inequality to derive elementary properties of the energies \(J^0(k)\) appearing
in the threshold $\Sigma$.
\begin{lem}\label{lem:energy}
    Let $V,w\in L^{3/2}(\R^{3})+L^{\infty}_{\e}(\R^{3})$ with $w$ even and $\Phi=(\varphi_{1},\cdots, \varphi_{N})\in \mathcal{M}_N$. Then the following hold:
    \begin{enumerate}
        \item [(i)] there exists a constant $C>0$ depending only on $N$, $V$ and $w$ such that
        \begin{align*}
            \frac{1}{2}\sum_{1\leq j\leq N}\|\nabla \varphi_{j}\|_{L^{2}(\R^{3})}^{2}-C\leq \mathcal{E}^{V}(\Psi_\Phi)=\mathcal  J^{V}(\Phi)\leq   2\sum_{1\leq j\leq N}\|\nabla \varphi_{j}\|_{L^{2}(\R^{3})}^{2}+C;
        \end{align*}
        \item [(ii)] $J^{0}(1)=0$ and  $J^{0}(k)\leq 0$  for all $k\geq 1$. Moreover, if   $(N-1)S\|w_{-}\|_{L^{3/2}(\R^{3})}\leq 1$, then $J^{0}(k)=0$ for all $1\le k\leq N$,  where $S$ is the Sobolev constant defined in \eqref{sobolev const}.
    \end{enumerate}
\end{lem}
\begin{proof}
{\bf (i)}. Since $\Phi=(\varphi_{1},\cdots,\varphi_{N})\in \mathcal{M}_{N}$, we have $\|\varphi_{j}\|_{L^2(\R^3)}=1$ and $\|\varphi_{j}\varphi_{k}\|_{L^1(\R^3)}\le1$.
Hence, if $N\ge2$, Lemma \ref{lem:D} with $\delta=\frac1{8(N-1)}$ yields
\begin{equation*}
\sum_{1\le j<k\le N}|D(\varphi_j,\varphi_k)|\le\frac14\sum_{j=1}^N\|\nabla\varphi_j\|_{L^2(\R^3)}^2+C,
\end{equation*}
where $C>0$ depends only on $w$ and $N$; for $N=1$ the left-hand side is zero and the estimate holds trivially.
Note that $\int_{\R^3}V\varphi^2\,dx=(W*\varphi^2)(0)$ with $W(x)=V(-x)$. Since $V\in L^{3/2}(\R^{3})+L^{\infty}_{\e}(\R^{3})$,  by Lemma \ref{lem:L32Le} (i) with $\delta=\frac18$,   there exists $C>0$ depending only on $V$ such that
\begin{align}\label{Vestlemc}
    |\langle\varphi_{j},V\varphi_{j}\rangle_{L^{2}(\R^{3})}|\leq \frac{1}{4}\|\nabla \varphi_{j}\|_{L^{2}(\R^{3})}^{2}+ C.
\end{align}
Combining these results with \eqref{def:J}, there exists a constant $C>0$ depending only on $N$, $V$ and $w$ such that 
\begin{align*}
     \frac{1}{2}\sum_{j=1}^{N}\|\nabla \varphi_{j}\|_{L^{2}(\R^{3})}^{2}-C\leq \mathcal{E}^{V}(\Psi_\Phi)=\mathcal  J^V(\Phi)\leq 2\sum_{j=1}^{N}\|\nabla \varphi_{j}\|_{L^{2}(\R^{3})}^{2}+C.
\end{align*}

\noindent{\bf (ii)}. We first claim that $J^{0}(k)\leq 0$ for all $k\geq 1$. We consider the set $\{\nu_{j}\}_{j=1}^k\subset \R^{3}$ satisfying $|\nu_{i}-\nu_{j}|> 2$ for $i\neq j$. Fix $\phi\in C^{\infty}_{0}(B(0,1))$ with $\|\phi\|_{L^{2}(\R^{3})}=1$,     and define 
$$
\phi_{j}^{(R)}(x):=R^{-3/2}\phi(R^{-1}x -\nu_{j}),
$$ where $R>0$ and $1\leq j\leq k$. Since  $\text{supp}(\phi_{j}^{(R)})$ are mutually disjoint, we have $(\phi_{1}^{(R)}, \cdots, \phi_{k}^{(R)})\in \mathcal{M}_{k}$. Moreover,  for $1\le i\ne j\le k$, since $\phi_i^{(R)}\phi_j^{(R)}\equiv0$ by the disjointness of the supports,
\begin{align*}
    |D(\phi_{i}^{(R)},\phi_{j}^{(R)})|=|\langle w*(\phi_{i}^{(R)})^{2}, (\phi_{j}^{(R)})^{2}\rangle_{L^{2}(\R^{3})}|\leq \|w*(\phi_{i}^{(R)})^{2}\|_{L^{\infty}(\R^{3})}\| \phi_{j}^{(R)} \|_{L^{2}(\R^{3})}^{2}.
\end{align*}
Note that for $w\in L^{3/2}(\R^{3})+L^{\infty}_{\e}(\R^{3})$, there exists   $w_1\in L^{3/2}(\R^{3})$ with $\|w-w_1\|_{L^{\infty}(\R^{3})}\leq \e$. Hence, by   H\"older's inequality and the facts $\|\phi_{j}^{(R)}\|_{L^{6}(\R^{3})}=R^{-1}\|\phi\|_{L^{6}(\R^{3})}$ and $\|\phi_{j}^{(R)}\|_{L^{2}(\R^{3})}=\|\phi\|_{L^{2}(\R^{3})}$, we obtain
\begin{align*}
    |w*(\phi_{j}^{(R)})^{2}|\leq |w_1|*(\phi_{j}^{(R)})^{2}+\e \|\phi_{j}^{(R)}\|_{L^{2}(\R^{3})}^{2}\leq R^{-2}\|\phi\|_{L^{6}(\R^{3})}^{2}\|w_1\|_{L^{3/2}(\R^{3})}+\e.
\end{align*}
Thus $\limsup_{R\to\infty}|D(\phi_i^{(R)},\phi_j^{(R)})|\le\e$, and since $\e>0$ is arbitrary, $D(\phi_i^{(R)},\phi_j^{(R)})\to0$   as $R\to\infty$. Combining this result  with the fact $\|\nabla \phi_{j}^{(R)}\|_{L^{2}(\R^{3})}=R^{-1}\|\nabla \phi\|_{L^{2}(\R^{3})}$,
\begin{align*}
   \mathcal  J^{0} (\phi_1^{(R)},\cdots,\phi_k^{(R)} )=\sum_{j=1}^k \|\nabla \phi_{j}^{(R)}\|_{L^{2}(\R^{3})}^{2}+\sum_{1\leq i<j\leq k} D(\phi_{i}^{(R)},\phi_{j}^{(R)})\to 0 \ \text{ as } \ R\to \infty.
\end{align*}
This proves $J^{0}(k) \leq 0$. Moreover, for $\phi\in \mathcal{M}_{1}$, $\mathcal J^0(\phi)=\|\nabla\phi\|^2\ge0$, so $J^0(1)\ge0$; together with $J^0(1)\le0$ this gives $J^0(1)=0$.

Finally, we show that $J^{0}(k)= 0$ if $(N-1)S\|w_-\|_{L^\frac32(\R^3)}\le 1$.
Since $\|w_-\|_{L^{3/2}(\mathbb R^3)}<\infty$ and $w$ is even, we have
\begin{align*}
 D(\varphi_i,\varphi_j) &\ge -\frac12\iint_{\R^3\times \R^3}w_-(x-y)|\varphi_i(x)\varphi_j(y)-\varphi_i(y)\varphi_j(x)|^2dxdy\\
&\ge -2\iint_{\R^3\times \R^3}w_-(x-y)|\varphi_i(x)\varphi_j(y)|^2dxdy\\
&\ge -2\|w_-\|_{L^\frac32(\R^3)}\|\varphi_j\|_{L^2(\R^3)}^2\|\varphi_i\|_{L^6(\R^3)}^2\ge  -2S\|w_-\|_{L^\frac32(\R^3)}\|\nabla \varphi_i\|_{L^2(\R^3)}^2.
\end{align*}
Exchanging the roles of $i$ and $j$, we also have $D(\varphi_i,\varphi_j)\ge-2S\|w_-\|_{L^{3/2}(\R^3)}\|\nabla\varphi_j\|_{L^2(\R^3)}^2$, and averaging the two bounds,
$$D(\varphi_i,\varphi_j)\ge-S\|w_-\|_{L^{3/2}(\R^3)}\big(\|\nabla\varphi_i\|_{L^2(\R^3)}^2+\|\nabla\varphi_j\|_{L^2(\R^3)}^2\big).$$
 Hence, we see that for $1\le k\le N$,
\begin{align*}
\mathcal  J^{0}(\varphi_1,\cdots,\varphi_k)&=\sum_{j=1}^k\|\nabla \varphi_j\|_{L^2(\R^3)}^2+\sum_{1\le i<j\le k}D(\varphi_i,\varphi_j)\\
&\ge \sum_{j=1}^k \big(1-(k-1)S\|w_-\|_{L^\frac32(\R^3)}\big)\|\nabla \varphi_j\|_{L^2(\R^3)}^2.
\end{align*}
Hence, if $(N-1)S\|w_-\|_{L^{3/2}(\R^3)}\le1$, then $J^0(k)\ge0$ for $1\le k\le N$, which together with $J^0(k)\le0$ gives $J^0(k)=0$.
\end{proof}
The following lemma shows that $h_\Phi u$ is a bounded linear functional on $H^1(\mathbb R^3)$ for every $u\in H^1(\R^3)$, so that the Hartree--Fock equations \eqref{HF} and the Palais--Smale condition of Definition \ref{ps seq def} make sense   in $H^{-1}(\mathbb R^3)$.
\begin{lem}\label{bdd sym of mean}
 Let $V,w\in L^{3/2}(\mathbb R^3)+L^\infty_\epsilon(\mathbb R^3)$ with $w$ even, and $\Phi=(\varphi_1,\cdots,\varphi_N)\in(H^1(\mathbb R^3))^N$. Then $h_\Phi$ defines a bounded symmetric operator from $H^1(\mathbb R^3)$ to $H^{-1}(\mathbb R^3)$, and for all $u,v\in H^1(\mathbb R^3)$,
$$|\langle v,h_\Phi u\rangle|\le C\Big(1+\sum_{j=1}^N\|\varphi_j\|_{H^1(\mathbb R^3)}^2\Big) \|u\|_{H^1(\mathbb R^3)} \|v\|_{H^1(\mathbb R^3)},$$
where $C>0$ depends only on $V$ and $w$.
\end{lem}
\begin{proof}
The form $(u,v)\mapsto\langle v,h_\Phi u\rangle$ is bilinear, and symmetric by Fubini’s theorem and the evenness of $w$. Writing $V=V_1+V_2$ with $V_1\in L^{3/2}(\R^3)$, $\|V_2\|_{L^\infty}\le1$, H\"older’s and Sobolev’s inequalities give
$$\Big|\int_{\R^3}\big(\nabla u\cdot\nabla v+Vuv\big)dx\Big|\le\big(2+S\|V_1\|_{L^{3/2}}\big)\|u\|_{H^1(\R^3)}\|v\|_{H^1(\R^3)}.$$
On the other hand, observe that Lemma \ref{lem:L32Le} (i) yields $\| w *(\phi\psi)\|_{L^\infty(\R^3)}\le C\|\phi\|_{H^1(\R^3)}\|\psi\|_{H^1(\R^3)}$. Then we have
$$\Big|\int_{\R^3}(w*\varphi_j^2)uv dx\Big|\le C\|\varphi_j\|_{H^1(\R^3)}^2\|u\|_{L^2(\R^3)}\|v\|_{L^2(\R^3)},
$$
and 
$$\Big|\int_{\R^3}\big(w*(\varphi_j u)\big)\varphi_j v dx\Big|\le  C\|\varphi_j\|_{H^1(\R^3)}^2 \|u\|_{H^1(\R^3)}\|v\|_{L^2(\R^3)}.$$
Summing over $j$, we prove the claim.
\end{proof}

We    establish the link between critical points  of $\mathcal E^V|_{\mathcal M}$ and the mean-field operator. The following lemma shows that the derivative of $\mathcal E^V|_{\mathcal M}$ at $\Psi_\Phi$ controls the $H^{-1}(\mathbb R^3)$-distance of
$h_\Phi\varphi_j$ from $\operatorname{span}\{\varphi_1,\cdots,\varphi_N\}$. 
Let $\Psi\in\mathcal M$ be a critical point of $\mathcal E^V|_{\mathcal M}$. For
$\xi\in T_\Psi\mathcal M$, we define
\[
\mathrm{d}^2(\mathcal E^V|_{\mathcal M})(\Psi)[\xi,\xi]
:=\frac{\mathrm{d}^2}{\mathrm{d}\theta^2}\mathcal E^V(\gamma(\theta))\Big|_{\theta=0},
\]
where $\gamma:(-\varepsilon,\varepsilon)\to\mathcal M$ is any $C^2$ curve with
$\gamma(0)=\Psi$ and $\gamma'(0)=\xi$. Since $\Psi$ is a critical point, this does not depend
on the choice of $\gamma$ and defines a quadratic form on $T_\Psi\mathcal M$, the Hessian of
$\mathcal E^V|_{\mathcal M}$ at $\Psi$. The Morse index of $\mathcal E^V|_{\mathcal M}$ at
$\Psi$ is the maximal dimension of a subspace of $T_\Psi\mathcal M$ on which the Hessian is
negative definite.
\begin{lem}\label{critical pt hf eq} 
Let $\Phi=(\varphi_1,\cdots,\varphi_N)\in\mathcal M_N$   and $\Lambda_{jk}:=\langle\varphi_k,h_\Phi\varphi_j\rangle$.  For $1\le j\le N$ and $\psi\in H^1(\mathbb{R}^3)$ with $\langle\psi,\varphi_k\rangle_{L^2(\mathbb{R}^3)}=0$ for all $1\le k\le N$, denote
$$\Theta_j(\psi):=\varphi_1\wedge\cdots\wedge\varphi_{j-1}\wedge\psi\wedge\varphi_{j+1}\wedge\cdots\wedge\varphi_N\in T_{\Psi_\Phi}\mathcal M.
$$
Then the following hold.
\begin{enumerate}[(i)]
\item The map $\psi\mapsto\Theta_j(\psi)$ is linear,
$\|\Theta_j(\psi)\|_{L^2(\R^{3N})}=\|\psi\|_{L^2(\R^3)}$,
\begin{equation}\label{derivative of e1}
\mathrm{d}\mathcal E^V(\Psi_\Phi)\bigl[\Theta_j(\psi)\bigr]=2\langle\psi,h_\Phi\varphi_j\rangle
\quad\text{and}\quad
\|\Theta_j(\psi)\|_{H^1(\R^{3N})}\le\sqrt{N!}\,\|\psi\|_{H^1(\R^3)}
\prod_{k\ne j}\|\varphi_k\|_{H^1(\R^3)}.
\end{equation}
\item For all $1\le j\le N$,
\begin{equation}\label{distance hphi from projection}
\Bigl\|h_\Phi\varphi_j-\sum_{k=1}^N\Lambda_{jk}\varphi_k\Bigr\|_{H^{-1}(\R^3)}
\le C_N\prod_{k=1}^N\|\varphi_k\|_{H^1(\R^3)}\Big(1+\sum_{k=1}^N\|\varphi_k\|_{H^1(\R^3)}\Big)
\bigl\|\mathrm{d}(\mathcal E^V|_{\mathcal M})(\Psi_\Phi)\bigr\|_{(T_{\Psi_\Phi}\mathcal M)^*},
\end{equation}
where $C_N>0$ depends only on $N$. In particular, if $\Psi_\Phi$ is a critical point of
$\mathcal E^V|_{\mathcal M}$, then $h_\Phi\varphi_j=\sum_{k=1}^N\Lambda_{jk}\varphi_k$ for all
$1\le j\le N$, and after a rotation $\Phi\mapsto U\Phi$ with $U\in O(N)$, the Hartree--Fock
equations \eqref{HF} hold for $U\Phi$ with some $\mu_1,\cdots,\mu_N\in\R$.
\item  If $\Psi_\Phi$ is a critical point of $\mathcal E^V|_{\mathcal M}$ and $\Phi$ satisfies
the Hartree--Fock equations \eqref{HF}, then
\[
\mathrm{d}^2(\mathcal E^V|_{\mathcal M})(\Psi_\Phi)\bigl[\Theta_j(\psi),\Theta_j(\psi)\bigr]
=2\bigl\langle\psi,(h_\Phi^{(j)}-\mu_j)\psi\bigr\rangle,
\]
where $h_\Phi^{(j)}$ is defined in \eqref{h phi j}.
\end{enumerate}
 \end{lem}
\begin{proof}
{\bf (i).} Since  the Slater determinant is linear in each entry, the map $\psi\mapsto\Theta_j(\psi)$ is linear.
 Since 
$
u_1\wedge\cdots\wedge u_N=\frac1{\sqrt{N!}}\sum_{\sigma\in\mathfrak S_N}\operatorname{sgn}(\sigma)\prod_{i=1}^N u_{\sigma(i)}(x_i) ,
$
it holds that  
$$
\|u_1\wedge\cdots\wedge u_N\|_{L^2(\mathbb R^{3N})}^2=\frac1{N!}\sum_{\sigma,\tilde\sigma\in\mathfrak S_N}\operatorname{sgn}(\sigma)\operatorname{sgn}(\tilde\sigma)\Big\langle\prod_{i=1}^Nu_{\sigma(i)}(x_i),\ \prod_{i=1}^Nu_{\tilde\sigma(i)}(x_i)\Big\rangle_{L^2(\mathbb R^{3N})}=\prod_{i=1}^N\|u_i\|_{L^2(\mathbb R^3)}^2 
$$
if $u_1,\cdots,u_N$ are mutually orthogonal in $L^2(\mathbb{R}^3)$, and
\begin{align*}
\|u_1\wedge\cdots\wedge u_N\|_{H^1(\mathbb R^{3N})}^2
&=\frac1{N!}\sum_{\sigma,\tilde\sigma\in\mathfrak S_N}\operatorname{sgn}(\sigma)\operatorname{sgn}(\tilde\sigma)\Big\langle\prod_{i=1}^Nu_{\sigma(i)}(x_i),\ \prod_{i=1}^Nu_{\tilde\sigma(i)}(x_i)\Big\rangle_{H^1(\mathbb R^{3N})}\\
&
\le\frac1{N!}\sum_{\sigma,\tilde\sigma\in\mathfrak S_N}\Big\|\prod_{i=1}^Nu_{\sigma(i)}(x_i)\Big\|_{H^1(\mathbb R^{3N})}\Big\|\prod_{i=1}^Nu_{\tilde\sigma(i)}(x_i)\Big\|_{H^1(\mathbb R^{3N})}
\\
&\le\frac1{N!}\sum_{\sigma,\tilde\sigma\in\mathfrak S_N}\prod_{i=1}^N\|u_i\|_{H^1(\mathbb R^3)}^2
=N!\prod_{i=1}^N\|u_i\|_{H^1(\mathbb R^3)}^2.
\end{align*} 
Thus we obtain $\|\Theta_j(\psi)\|_{L^2(\R^{3N})}=\|\psi\|_{L^2(\R^3)}$ and $\|\Theta_j(\psi)\|_{H^1(\mathbb R^{3N})}\le \sqrt{N!}\|\psi\|_{H^1(\mathbb R^3)}\prod_{k\ne j}\|\varphi_k\|_{H^1(\mathbb R^3)}$.

 For $\theta\in \R$ and $\psi\in H^1(\mathbb{R}^3)$ with $\|\psi\|_{L^2(\R^3)}=1$ and $\langle\psi,\varphi_k\rangle_{L^2(\mathbb{R}^3)}=0$ for all $1\le k\le N$, let  
$$
u_\theta:=\cos\theta \varphi_j+\sin\theta \psi \ \ \text{ and }\ \ \gamma(\theta):=\varphi_1\wedge\cdots\wedge\varphi_{j-1}\wedge(\cos \theta\varphi_j+\sin \theta \psi )\wedge\varphi_{j+1}\wedge\cdots\wedge\varphi_N\in  \mathcal M,
$$
so that $\gamma'(0)=\Theta_j(\psi)\in T_{\Psi_\Phi}\mathcal M$. 
By \eqref{e and j}, we have
\begin{equation}\label{energy ex for deri}
\begin{aligned}
\mathcal{E}^V( \gamma(\theta))&=\sum_{\substack{i=1\\ i\neq j}}^N\int_{\R^3}
\bigl(|\nabla \varphi_i|^2+V|\varphi_i|^2\bigr)\,\mathrm{d}x+\sum_{\substack{1\le i<\ell\le N\\i,\ell\neq j}}D(\varphi_i,\varphi_\ell)\\
&\quad + \int_{\R^3}
\bigl(|\nabla u_\theta|^2+V|u_\theta|^2\bigr)\,\mathrm{d}x+\sum_{\substack{i=1\\i \neq j}}^ND(\varphi_i,u_\theta) =\mathcal  J^V\big((\varphi_{i})_{i\in [N]\setminus \{j\}}\big)+\langle u_\theta,  h_\Phi^{(j)}u_\theta \rangle,
\end{aligned}
\end{equation}
where $h_\Phi^{(j)}$ is given in \eqref{h phi j}.
Note that since $h_\Phi^{(j)}\varphi_j=h_\Phi \varphi_j$ and $h_\Phi$ is symmetric, it holds that
\begin{equation}\label{energy ex for deri1}
\begin{aligned}
\langle u_\theta,  h_\Phi^{(j)}u_\theta \rangle&=\langle \cos\theta \varphi_j+\sin\theta \psi,  h_\Phi^{(j)}(\cos\theta \varphi_j+\sin\theta \psi) \rangle\\
&=\cos^2\theta\langle  \varphi_j,  h_\Phi^{(j)}\varphi_j \rangle+\sin^2\theta\langle  \psi,  h_\Phi^{(j)}\psi\rangle+2\sin\theta \cos\theta\langle  \psi,  h_\Phi^{(j)}\varphi_j\rangle\\
&= \cos^2\theta\langle  \varphi_j,  h_\Phi \varphi_j \rangle+\sin^2\theta\langle\psi,h^{(j)}_\Phi\psi\rangle+2\sin\theta \cos\theta\langle  \psi,  h_\Phi \varphi_j\rangle,
\end{aligned}
\end{equation} 
and thus
\begin{equation}\label{derivative of e}
\mathrm{d}\mathcal E^V(\Psi_\Phi)\big[\Theta_j(\psi)\big]=\frac{d}{d\theta}\mathcal{E}^V( \gamma(\theta))\Big|_{\theta=0}=2\langle  \psi,  h_\Phi \varphi_j\rangle.
\end{equation}
Both sides of \eqref{derivative of e} are linear in $\psi$, so it holds for every $\psi\in H^1(\R^3)$ with
$\langle\psi,\varphi_k\rangle_{L^2(\R^3)}=0$ for all $1\le k\le N$. 

\noindent{\bf (ii).} Denote 
$$
P\psi:=\sum_{k=1}^N\langle \psi,\varphi_k\rangle_{L^2(\R^3)}\varphi_k,
$$
so that 
$\Big\langle (1-P)\psi,\sum_{k=1}^N\Lambda_{jk}\varphi_k\Big\rangle=0
$, $
\Big\langle P\psi,h_\Phi\varphi_j-\sum_{k=1}^N\Lambda_{jk}\varphi_k\Big\rangle=0$ 
and
$$
\|(1-P)\psi\|_{H^1(\R^3)}\le\|\psi\|_{H^1(\R^3)}+\sum_{k=1}^N|\langle\psi,\varphi_k\rangle_{L^2(\R^3)}|\,\|\varphi_k\|_{H^1(\R^3)}\le\Big(1+\sum_{k=1}^N\|\varphi_k\|_{H^1(\R^3)}\Big)\|\psi\|_{H^1(\R^3)}.
$$
Then by \eqref{derivative of e1}, we obtain
\begin{align*}
\Big|\Big\langle \psi,h_\Phi\varphi_j-\sum_{k}\Lambda_{jk}\varphi_k\Big\rangle\Big|&=\Big|\Big\langle P\psi+(1-P)\psi,h_\Phi\varphi_j-\sum_{k}\Lambda_{jk}\varphi_k\Big\rangle\Big|=\big|\langle (1-P)\psi,h_\Phi\varphi_j\rangle\big|\\
&= \frac12\Big|\mathrm{d}\mathcal E^V(\Psi_\Phi)\big[\Theta_j\big((1-P)\psi\big)\big]\Big|\\
&\le \frac12\big\|d(\mathcal E^V|_{\mathcal M})(\Psi_\Phi)\big\|_{(T_{\Psi_\Phi}\mathcal M)^*}\big\|\Theta_j\big((1-P)\psi\big)\big\|_{H^1(\R^{3N})}\\
&\le \frac12C_N\prod_{k=1}^N\|\varphi_k\|_{H^1(\R^3)}\Big(1+\sum_{k=1}^N\|\varphi_k\|_{H^1(\R^3)}\Big)\big\|d(\mathcal E^V|_{\mathcal M})(\Psi_\Phi)\big\|_{(T_{\Psi_\Phi}\mathcal M)^*} \|\psi\|_{H^1(\R^3)},
\end{align*}
where we used that $\mathrm{d}\mathcal E^V(\Psi_\Phi)$ and $d(\mathcal E^V|_{\mathcal M})(\Psi_\Phi)$ agree on $T_{\Psi_\Phi}\mathcal M$, which implies \eqref{distance hphi from projection}.
In particular, if $\Psi_\Phi$ is a critical point of $\mathcal E^V|_{\mathcal M}$,  by \eqref{distance hphi from projection} and the fact that $d(\mathcal E^V|_{\mathcal M})(\Psi_\Phi)=0$, it holds that $h_\Phi\varphi_j=\sum_{k}\Lambda_{jk}\varphi_k$ in $H^{-1}(\R^3)$. Observe that $\Lambda=(\Lambda_{jk})_{j,k\in [N]}$ is a symmetric matrix since $h_\Phi$ is symmetric. Let $U\in  O(N)$ be such that $U\Lambda U^{\mathsf T}=\operatorname{diag}(\mu_1,\cdots,\mu_N)$. Since
$h_{U\Phi}=h_{\Phi}$, we see that
 $U\Phi$ satisfies  the Hartree--Fock equations \eqref{HF} with multipliers $\mu_j$ because
$$
h_{\Phi}(U\Phi)_j=\sum_{k=1}^N(U\Lambda U^{\mathsf T})_{jk}(U\Phi)_k=\sum_{k=1}^N\mu_j\delta_{jk} (U\Phi)_k=\mu_j (U\Phi)_j \text{ in } H^{-1}(\R^3).
$$ 

\noindent{\bf (iii).} 
Assume that  $\Psi_\Phi$ is a critical point of $\mathcal E^V|_{\mathcal M}$ and $\Phi$ satisfies
the Hartree--Fock equations \eqref{HF}. Then by \eqref{energy ex for deri} and \eqref{energy ex for deri1}, it holds that
$$
\mathrm{d}^{2}(\mathcal E^V|_{\mathcal M}) (\Psi_\Phi)\big[\Theta_j(\psi),\Theta_j(\psi)\big]= \frac{\mathrm{d}^{2}}{d\theta^2}\mathcal{E}^V( \gamma(\theta))\Big|_{\theta=0}=2(\langle\psi,h^{(j)}_\Phi\psi\rangle-\langle  \varphi_j,  h_\Phi \varphi_j \rangle)=2\bigl\langle\psi,(h_\Phi^{(j)}-\mu_j)\psi\bigr\rangle
$$
for $\psi\in H^1(\R^3)$ with $\|\psi\|_{L^2(\R^3)}=1$ and
$\langle\psi,\varphi_k\rangle_{L^2(\R^3)}=0$ for all $1\le k\le N$. By homogeneity, it holds for every $\psi\in H^1(\R^3)$ with
$\langle\psi,\varphi_k\rangle_{L^2(\R^3)}=0$ for all $1\le k\le N$. 
\end{proof}
\section{\bf Weak limits and the Hartree--Fock threshold}\label{sec:config}

In this section we study the Hartree--Fock energy along sequences in $\mathcal M_N$ whose orbitals converge only weakly in $H^1(\mathbb{R}^3)$. The main result is Corollary \ref{lower bdd of hf energy for any weak conv seq}, which is the lower bound \cite[(2.2)]{Lewin18} and the key ingredient in the proof of Theorem \ref{main thm ps} in Section \ref{proof of thm1}.
Throughout this section,   $\Phi_n=(\varphi_{1,n},\cdots,\varphi_{N,n})\in\mathcal M_N$ denotes a sequence  such that 
\begin{equation}\label{hf seq}
\varphi_{j,n}\rightharpoonup\varphi_j\ \text{ weakly in }H^1(\mathbb R^3)  \ \text{ and } \ \langle\varphi_j,\varphi_k\rangle_{L^2(\mathbb R^3)}=\|\varphi_j\|_{L^2(\mathbb R^3)}^2\delta_{jk}.
\end{equation}
For $1\le j\le N$, let 
$$
r_{j,n}:=\varphi_{j,n}-\varphi_j, \  a_j:=\|\varphi_j\|_{L^2(\mathbb R^3)}^2\in[0,1]  \ \text{ and } \ b_j:=1-a_j.
$$
 We write
\[
[N] =\{1,\cdots,N\} , \ \ 
A:=\{j\in[N]:\ a_j>0\}  \ \textup{ and } \  B:=\{j\in[N]:\ b_j>0\}.
\] 
Note that since $a_j+b_j=1$, we have $A\cup B=[N],$
$$
 \ A\cap B=\{j\in [N]: 0<a_j<1\}, \  [N]\setminus B=\{j\in [N]: a_j=1\}\ \textup{ and }\ [N]\setminus A=\{j\in [N]: a_j=0\}.
$$   
We define
\begin{equation}\label{def of eta and xi}
\eta_j:=a_j^{-1/2}\varphi_j\quad(j\in A) \ \textup{ and }\
\xi_{j,n}:=b_j^{-1/2}r_{j,n}\quad(j\in B).
\end{equation}
Then
\begin{equation}\label{superpos}
\varphi_{j,n}=\sqrt{a_j}\eta_j+\sqrt{b_j}\xi_{j,n}\ \ (j\in A\cap B), \ \ \varphi_{j,n}=\xi_{j,n}\ \ \ (j\notin A), \ \ \varphi_{j,n}=\eta_j+r_{j,n} \ \  (j\notin B).
\end{equation}  
Moreover,
\begin{equation}\label{ortho normalized}
\text{ the family }    (\eta_j)_{j\in A}  \text{ is orthonormal in }L^2(\R^3), \text{ and}\ \langle \xi_{j,n},\xi_{k,n}\rangle_{L^{2}(\R^{3})}=\delta_{jk}+o_n(1)  \ \text{ for all } \ j,k\in B.
\end{equation}
 Indeed, by \eqref{hf seq},     $\langle \eta_j,\eta_k\rangle_{L^{2}(\R^{3})}=(a_ja_{k})^{-1/2}\langle \varphi_{j},\varphi_{k}\rangle=\delta_{jk}$ for $j,k\in A$. Also, since $\varphi_{j,n}\rightharpoonup\varphi_j$ weakly in $H^1(\R^3)$, we have
\begin{align*}
 \langle r_{j,n}, r_{k,n} \rangle=(1+a_j)\delta_{jk}-\langle \varphi_{j,n}, \varphi_k \rangle -\langle \varphi_j, \varphi_{k,n} \rangle=b_j\delta_{jk}+o_n(1),
\end{align*}
which implies that $\langle \xi_{j,n},\xi_{k,n}\rangle_{L^{2}(\R^{3})}=\delta_{jk}+o_n(1)$ for all $j,k\in B$.
 Finally, we set
\begin{equation}\label{pieces}
\begin{aligned}
&T_j:=\langle \eta_j,(-\Delta+V)\eta_j\rangle\quad(j\in A), \quad\quad\quad D_{jk}:=D(\eta_j,\eta_k)\quad(j,k\in A),\\
&T'_{j,n}:=\|\nabla \xi_{j,n}\|_{L^{2}(\R^{3})}^2\quad(j\in B),  \ \  \quad\quad\quad D'_{jk,n}:=D(\xi_{j,n},\xi_{k,n})\quad(j,k\in B),\\
 &T_j:=0 \text{ if } j\not\in A,\; \; D_{jk}:=0 \text{ if } j\notin A \text{ or } k\notin A, \text{ and } T'_{j,n}:=0 \text{ if } j\not\in B,\; D'_{jk,n}:=0 \text{ if } j\notin B \text{ or }k\notin B.
\end{aligned}
\end{equation}

\begin{defn}[configurations]\label{confi weight and energy}
A  {configuration} is a subset $I\subset[N]$. For a {configuration} $I\subset[N]$, we define   the configuration weight
\[
q_I:=\prod_{j\in I}a_j\prod_{j\in [N]\setminus I}b_j\ \in[0,1]
\]
(an empty product is $1$). The {configuration} $I$ is {admissible} if $q_I>0$, that is, if
$[N]\setminus B\subset I\subset A$ (equivalently, $I\subset A$ and $[N]\setminus I\subset B$).    Note that $[N]\setminus B=\{j\in [N]: a_j=1\}\subset A$, so that admissible configurations always exist. The energy of a configuration $I$ is
\begin{equation}\label{def:E}
E_{I,n}:=  \sum_{j\in I}T_j+\sum_{\substack{j<k\\ j,k\in I}}D_{jk}
+\sum_{j\in [N]\setminus I}T'_{j,n}+\sum_{\substack{j<k\\ j,k\in [N]\setminus I}}D'_{jk,n},
\end{equation}
where, by the convention in \eqref{pieces}, all terms are defined for every $I\subset[N]$.
Note that if $I$ is admissible, then $(\eta_j)_{j\in I}$ and $(\xi_{j,n})_{j\in  [N]\setminus I}$ are defined and 
\begin{equation*}
E_{I,n} =\mathcal  J^{V}\big((\eta_j)_{j\in I}\big)+\mathcal  J^{0}\big((\xi_{j,n})_{j\in [N]\setminus I}\big).
\end{equation*}
\end{defn}

The following lemma collects the elementary identities for these weights. They will be used in Lemma \ref{seq energy expansion}   to write $\mathcal J^V(\Phi_n)$, up to $o_n(1)$, as a convex combination of the configuration energies $E_{I,n}$.
\begin{lem}\label{lem:weights}
Let $S\subset[N]$ and, for $J\subset S$, let
\[
q^S_J:=\prod_{i\in J}a_i\prod_{i\in S\setminus J}b_i ,
\]
so that $q_J=q^{[N]}_J$. Then
\begin{enumerate}[(i)]
\item  $q^S_J>0$ if and only if $J\subset A$ and
$S\setminus J\subset B$.
\item For disjoint $S',S''\subset S$,
$$
\sum_{\substack{J\subset S\\ S'\subset J,  J\cap S''=\emptyset}}q^S_J=\prod_{i\in S'}a_i\prod_{i\in S''}b_i .
$$
In particular, $\sum_{J\subset S}q^S_J=1$  and for distinct $i,l,k\in S$, 
$$
\sum_{\substack{J\subset S\\ i\in J}}q^S_J=a_i,\qquad
\sum_{\substack{J\subset S\\ \{i,l\}\subset J}}q^S_J=a_ia_l,\qquad
\sum_{\substack{J\subset S\\ \{i,l,k\}\subset J}}q^S_J=a_ia_la_k,
$$
$$
\sum_{\substack{J\subset S\\ i\notin J}}q^S_J=b_i,\qquad
\sum_{\substack{J\subset S\\ J\cap\{i,l\}=\emptyset}}q^S_J=b_ib_l,\qquad
\sum_{\substack{J\subset S\\ J\cap\{i,l,k\}=\emptyset}}q^S_J=b_ib_lb_k .
$$ 
\item   For $c_j, d_{jk}\in \R$, 
$$
\sum_{I\subset[N]}q_I \Big( \sum_{j \in I}c_j+  \sum_{\substack{j<k\\ j,k\in I}}d_{jk} \Big) = \sum_{j=1}^{N}a_jc_j+ \sum_{1\le j<k\le N}a_ja_kd_{jk}   
$$
and
$$
\sum_{I\subset[N]}q_I \Big(  \sum_{j \in [N]\setminus I}c_j+  \sum_{\substack{j<k\\ j,k\in [N]\setminus I}}d_{jk} \Big) = \sum_{j=1}^{N}b_jc_j+ \sum_{1\le j<k\le N}b_jb_kd_{jk}.   
$$
\end{enumerate}
\end{lem}
\begin{proof}
\noindent    {\bf (i)}. It  is immediate from the definition, since $a_i,b_i\ge0$.

  \noindent    {\bf (ii)}. Let $S',S''\subset S$ be disjoint. Then it holds that
\begin{align*}
\sum_{\substack{J\subset S\\ S'\subset J,  J\cap S''=\emptyset}}q^S_J
&=\prod_{i\in S'}a_i\prod_{i\in S''}b_i \sum_{\substack{K\subset S\setminus (S'\cup S'') }}\Big(\prod_{i\in K}a_i\prod_{i\in S\setminus (S'\cup S''\cup K)}b_i\Big)\\
&= \prod_{i\in S'}a_i\prod_{i\in S''}b_i  \prod_{i\in S\setminus (S'\cup S'' )}(a_i+b_i)= \prod_{i\in S'}a_i\prod_{i\in S''}b_i, 
\end{align*}
where the second equality follows by expanding the product $\prod_{i\in S\setminus (S'\cup S'' )}(a_i+b_i)$.
The special cases correspond to 
$$
(S',S'')=(\emptyset,\emptyset),  (\{i\},\emptyset), (\emptyset,\{i\}), (\{i,l\},\emptyset), (\emptyset,\{i,l\}), (\{i,l,k\},\emptyset) \text{ and } (\emptyset,\{i,l,k\}).
$$ 

  \noindent  {\bf (iii)}. Let  $c_j, d_{jk}\in \R$.  
Interchanging the order of summation, we have
\begin{align*}
\sum_{I\subset[N]}q_I \Big( \sum_{j \in I}c_j+  \sum_{\substack{j<k\\ j,k\in I}}d_{jk} \Big) &=   \sum_{j=1}^N \sum_{\substack{I\subset[N]\\ j\in I}}q_I c_j+  \sum_{1\le j<k\le N} \sum_{\substack{I\subset[N]\\ \{j,k\}\subset  I}} q_Id_{jk} \\
&= \sum_{j=1}^{N}a_jc_j+ \sum_{1\le j<k\le N}a_ja_kd_{jk}   
\end{align*}
and
\begin{align*}
\sum_{I\subset[N]}q_I \Big(  \sum_{j \in [N]\setminus I}c_j+  \sum_{\substack{j<k\\ j,k\in [N]\setminus I}}d_{jk} \Big) &=   \sum_{j=1}^N \sum_{\substack{I\subset[N]\\ j\notin I}}q_I c_j+  \sum_{1\le j<k\le N} \sum_{\substack{I\subset[N]\\  I\cap \{j,k\}=\emptyset}} q_Id_{jk} \\
& = \sum_{j=1}^{N}b_jc_j+ \sum_{1\le j<k\le N}b_jb_kd_{jk}.   
\end{align*}
\end{proof}
 
We can now state the main identity of this section. It shows that, up to $o_n(1)$, the Hartree--Fock energy of $\Phi_n$ is the average of the configuration energies $E_{I,n}$ with respect to the weights $q_I$, plus the kinetic energy of the remainders $r_{j,n}$ with $j\notin B$.
 \begin{lem}\label{seq energy expansion}  
Let $\Phi_n$ be as in \eqref{hf seq}. Then
\begin{equation*}
\mathcal  J^V(\Phi_n)=\sum_{\substack{I\subset[N],\\ I \, \mathrm{admissible}}}q_IE_{I,n}+\sum_{j\notin B} \|\nabla r_{j,n}\|_{L^2(\R^3)}^2+o_n(1).
\end{equation*}
\end{lem}
\begin{proof} 
Since $\|r_{j,n}\|_{H^1(\R^{3})}$ is uniformly bounded in $n$ for every $j$, and  
\begin{equation}\label{r l2 vanish}
\|r_{j,n}\|_{L^{2}(\R^{3})}^{2}=b_{j}+o_{n}(1)=o_n(1) \ \text{ for }\ j\notin B,
\end{equation}   
Lemma \ref{lem:D} and the symmetry of $D$ imply 
\begin{equation}\label{pair energy vanish1}
 D(r_{j,n},r_{k,n})=  o_{n}(1) \ \ \text{if } \  j\notin B \text{ or } k\notin B.    
\end{equation}
  By  \eqref{pair energy vanish1} and  Lemma \ref{lem:split}, it holds that
\begin{align*}
\mathcal  J^V(\Phi_n)&=\sum_{j=1}^N \langle\varphi_{j,n} ,(-\Delta+V)\varphi_{j,n}\rangle+\sum_{1\le j<k\le N}D(\varphi_{j,n},\varphi_{k,n})\\
&=\sum_{j=1}^N\langle \varphi_j,(-\Delta+V)\varphi_j\rangle+\sum_{j=1}^N\|\nabla r_{j,n}\|_{L^2(\R^3)}^2+ \sum_{1\leq j<k\leq N}D(\varphi_{j },\varphi_{k }) + \sum_{1\leq j<k\leq N}D(r_{j,n},r_{k,n})+o_n(1)\\
&=\sum_{j\in A}a_jT_j+\sum_{j\in B}b_jT_{j,n}'+\sum_{\substack{1\leq j<k\leq N \\ j,k\in A}}a_ja_kD_{jk}
+\sum_{\substack{1\leq j<k\leq N\\ j,k\in B}}b_jb_kD'_{jk,n}+\sum_{j\notin B} \|\nabla r_{j,n}\|_{L^2(\R^3)}^2+o_n(1).
\end{align*} 
 For any non-admissible configuration $I$, we   have   $q_I=0$, so the sum over admissible $I$ may be replaced by the sum over all $I\subset[N]$. Hence, by Lemma \ref{lem:weights} (iii), since $a_j=0$ for $j\notin A$ and $b_j=0$ for $j\notin B$, we obtain
\begin{equation}\label{avg:exact}
\begin{aligned}
\sum_{\substack{I\subset[N],\\ I \, \mathrm{admissible}}}q_IE_{I,n}
&=\sum_{ I\subset[N] }q_I\Big(\sum_{j\in I}T_j+\sum_{\substack{j<k\\ j,k\in I}}D_{jk}
+\sum_{j\in [N]\setminus I}T'_{j,n}+\sum_{\substack{j<k\\ j,k\in [N]\setminus I}}D'_{jk,n}\Big)\\
&=\sum_{j\in A}a_jT_j+\sum_{j\in B}b_jT'_{j,n}
+\sum_{\substack{j<k\\ j,k\in A}}a_ja_kD_{jk}
+\sum_{\substack{j<k\\ j,k\in B}}b_jb_kD'_{jk,n}.
\end{aligned}
\end{equation}
Comparing \eqref{avg:exact} with the energy expansion for $\mathcal  J^V(\Phi_n)$ obtained above, we prove the claim.

\end{proof}

We next bound each configuration energy from below. In particular, for every admissible configuration $I\ne[N]$, the configuration energy $E_{I,n}$ is at least $\Sigma$, up to $o_n(1)$, which explains the role of the threshold $\Sigma$.
\begin{lem}\label{lem:lower} 
There exist $n_0\in\N$ and a sequence $\epsilon_n\to0$ such that for every admissible
configuration $I$ and every $n\ge n_0$,
\[
E_{I,n}  \ge  J^V(|I|)+J^0(N-|I|)-\epsilon_n .
\]
In particular, $E_{I,n}\ge\Sigma-\epsilon_n$ for every admissible configuration
$I\ne[N]$.
\end{lem}
\begin{proof}
Let $I$ be an admissible configuration, so that $I\subset A$ and $[N]\setminus I\subset B$. Observe that if $I\ne\emptyset$, by \eqref{ortho normalized}, we have $(\eta_j)_{j\in I}\in \mathcal{M}_{|I|}$, and thus by \eqref{def:J}, \eqref{J minimization} and
\eqref{pieces},
\begin{equation}\label{inside energy}
\sum_{j\in I}T_j+\sum_{\substack{j<k\\ j,k\in I}}D_{jk}
=\begin{cases}\mathcal  J^V\bigl((\eta_j)_{j\in I}\bigr) &\text{ if } I\neq \emptyset \\ 0 &\text{ if } I=\emptyset\end{cases} \ge\ J^V(|I|).
\end{equation} 
Next, we claim that
\begin{equation}\label{outside energy1}
\sum_{j\in [N]\setminus I}T'_{j,n}+\sum_{\substack{j<k\\ j,k\in [N]\setminus I}}D'_{jk,n} \ge J^0(|[N]\setminus I|)-o_n(1).
\end{equation}
Combining
\eqref{def:E},  \eqref{inside energy} and \eqref{outside energy1}, we have  
\begin{align*}
E_{I,n} &=\sum_{j\in I}T_j+\sum_{\substack{j<k\\ j,k\in I}}D_{jk}
+\sum_{j\in [N]\setminus I}T'_{j,n}+\sum_{\substack{j<k\\ j,k\in [N]\setminus I}}D'_{jk,n}\ge J^V(|I|)+J^0(|[N]\setminus I|)-o_n(1),
\end{align*}
which is the desired estimate.
To prove the claim, we consider two cases.

\noindent{\bf Case  1}. If $[N]\setminus I=\emptyset$,  
$$
\sum_{j\in [N]\setminus I}T'_{j,n}+\sum_{\substack{j<k\\ j,k\in [N]\setminus I}}D'_{jk,n}=0=J^0(0),
$$
by the convention $J^0(0)=0$.

\noindent{\bf Case 2}. Assume that $[N]\setminus I\ne\emptyset$. Note that    since $\xi_{j,n}=b_j^{-1/2}(\varphi_{j,n}-\varphi_j)$ and $b_j>0$ for $j\in [N]\setminus I$,   $\{\xi_{j,n}\}_n$ is  bounded in $H^{1}(\R^{3})$ for all $j\in [N]\setminus I$.    Let
\[
m:=|[N]\setminus I|,
\qquad
G_n:=\bigl(\langle \xi_{j,n},\xi_{k,n}\rangle_{L^2(\mathbb R^3)}\bigr)_{j,k\in [N]\setminus I}
\]
be the Gram matrix of \((\xi_{j,n})_{j\in [N]\setminus I}\), and let
\(\mathrm{Id}\) denote the \(m\times m\) identity matrix. 
Since $G_n\to \text{Id}$ in operator norm as $n\to \infty$ (see \eqref{ortho normalized}) and the map $M\mapsto M^{-1/2}$ is continuous at $M=\mathrm{Id}$, we see that for large $n$,   $G_n^{-1/2}$ is well-defined and $(G_n^{-1/2})_{jk}\to \delta_{jk}$ as $n\to \infty$. For $j\in [N]\setminus I$, denote
$$
\widetilde{\xi}_{j,n}:=\sum_{k\in [N]\setminus I}(G_n^{-1/2})_{kj}\xi_{k,n}.
$$
Then a direct computation shows that  for  $j,k\in [N]\setminus I$,
$$
\langle \widetilde{\xi}_{j,n},\widetilde{\xi}_{k,n}\rangle_{L^2(\R^3)}=(G_n^{-1/2}G_nG_n^{-1/2})_{jk}=\delta_{jk}.
$$
Moreover, since $\widetilde{\xi}_{j,n}-\xi_{j,n}=\sum_{k\in [N]\setminus I}(G_n^{-1/2}-\mathrm{Id})_{kj}\xi_{k,n}$ and $(G_n^{-1/2})_{kj}\to \delta_{kj}$ as $n\to \infty$,   we obtain
$$
\|\widetilde{\xi}_{j,n}-\xi_{j,n}\|_{H^1(\R^3)}\le \sum_{k\in [N]\setminus I}\big|(G_n^{-1/2}-\mathrm{Id})_{kj}\big| \|\xi_{k,n}\|_{H^1(\R^3)}\to 0 \ \text{ as } \ n\to \infty.
$$ 
Hence, $(\widetilde{\xi}_{j,n})_{j\in [N]\setminus I}\in\mathcal{M}_m$ satisfies
$\|\widetilde \xi_{j,n}- \xi_{j,n}  \|_{ H^1(\R^3) }\to 0$ as $n\to \infty$ for all $j\in [N]\setminus I$. It follows  from \eqref{def:J}, \eqref{J minimization}, 
\eqref{pieces} and Lemma \ref{lem:D} that
\begin{equation*}
\sum_{j\in [N]\setminus I}T'_{j,n}+\sum_{\substack{j<k\\ j,k\in [N]\setminus I}}D'_{jk,n}=\mathcal  J^0\bigl((\xi_{j,n})_{j\in [N]\setminus I}\bigr)
=\mathcal  J^0\big(( \widetilde{\xi}_{j,n})_{j\in [N]\setminus I}\big)+o_n(1)  \ge  J^0(|[N]\setminus I|)-o_n(1).
\end{equation*}

Since there are only finitely many configurations, $n_0$ and $\epsilon_n\to0$ in the result can be chosen independently of $I$. Finally, if $I\ne[N]$, then $N-|I|\in\{1,\cdots,N\}$ and $J^V(|I|)+J^0(N-|I|)\ge\Sigma$ by \eqref{def:Sigma}. 
\end{proof}

Combining Lemmas \ref{lem:weights}–\ref{lem:lower}, we obtain the following lower bound on the Hartree--Fock energy  of an arbitrary bounded sequence in $\mathcal M_N$, which is exactly \cite[(2.2)]{Lewin18}. This inequality was proved in \cite{Lewin11} by geometric methods in the $N$-particle space (see \cite[Remark 6]{Lewin18}). For the reader's convenience, we give here a self-contained proof, which works directly with the orbitals.
\begin{cor}\label{lower bdd of hf energy for any weak conv seq}
Let $\Theta_n=(\theta_{1,n},\cdots,\theta_{N,n})\in\mathcal M_N$ be a  bounded sequence   in $(H^1(\mathbb R^3))^N$, and let $\Theta_{n_\ell}$ be any subsequence such that $\theta_{j,n_\ell}\rightharpoonup\theta_j$ weakly in $H^1(\mathbb R^3)$ as $\ell\to \infty$. Then
$$
\liminf_{\ell\to\infty} \mathcal E^V(\Psi_{\Theta_{n_\ell}})=\liminf_{\ell\to\infty} \mathcal J^V (\Theta_{n_\ell})\ \ge\ \big(1-\|\Psi_\Theta\|_{L^2(\mathbb R^{3N})}^2\big)\,\Sigma+\mathcal E^V(\Psi_\Theta),  $$
where  $\Theta:=(\theta_1,\cdots, \theta_N)$ and $\Psi_\Theta$ is defined in \eqref{def of psi phi}.
\end{cor} 
\begin{proof}
Observe that by \eqref{e and j}, $\mathcal E^V(\Psi_{\Theta_{n_\ell}})=  \mathcal J^V (\Theta_{n_\ell})$. Passing to a subsequence, we may assume that $\theta_{j,n}\rightharpoonup\theta_j$ weakly in $H^1(\mathbb R^3)$ as $n\to \infty$ for every $j$. The Gram matrix  $G:=(\langle \theta_{j},\theta_{k}\rangle_{L^2(\R^3)})_{j,k\in [N] }$ is   real symmetric, so there exists $U=(U_{jk})_{j,k\in [N]}\in O( N)$ such that 
$$
U GU^{\mathsf T}=\operatorname{diag}(a_1,\cdots, a_N),
$$
where $a_1,\cdots, a_N\in \R$.
 Define  
$$
\varphi_j :=\sum_{k=1}^N U_{jk}\theta_k, \ \ \varphi_{j,n}:=\sum_{k=1}^N U_{jk}\theta_{k,n}, \ \   \Phi:=(\varphi_1,\cdots,\varphi_N)   \ \text{ and } \  \Phi_n:=(\varphi_{1,n},\cdots,\varphi_{N,n}).   
$$
Then we see that
$$
\langle\varphi_{j,n},\varphi_{k,n}\rangle_{L^2(\mathbb R^3)}=\delta_{jk}, \ \varphi_{j,n}\rightharpoonup \varphi_j \text{ weakly in } H^1(\R^3),  \langle\varphi_j,\varphi_k\rangle_{L^2(\mathbb R^3)}=a_j\delta_{jk}    \text{ and }   a_j=\|\varphi_j\|_{L^2(\mathbb R^3)}^2 \in [0,1].
$$
    This implies that $\Phi_n\in \mathcal M_N$ satisfies \eqref{hf seq}.    
By multilinearity and antisymmetry of the wedge product, we have $\Psi_{\Phi}=\det(U)\,\Psi_{\Theta}$ and $\Psi_{\Phi_n}=\det(U)\,\Psi_{\Theta_n}$, so $\|\Psi_{\Phi}\|_{L^2(\mathbb R^{3N})}=\|\Psi_{\Theta}\|_{L^2(\mathbb R^{3N})}$, $\mathcal E^V(\Psi_{\Phi})=\mathcal  E^V(\Psi_{\Theta})$ and 
$$
\mathcal  J^V(\Phi_n)=\mathcal E^V(\Psi_{\Phi_n})=\mathcal  E^V(\Psi_{\Theta_n})=\mathcal  J^V(\Theta_n).
$$
Moreover, $\|\Psi_{\Phi}\|_{L^2(\R^{3N})}^2=\prod_{j  =1}^N\|\varphi_j\|_{L^2(\mathbb R^3)}^2=\prod_{j  =1}^Na_j=q_{[N]}$ by the  determinant formula, and
$$
\mathcal E^V(\Psi_{\Phi})= q_{[N]}E_{[N],n}.
$$  
Indeed, if for some $a_j=0$, then both sides vanish. Otherwise,    $[N]$ is admissible and $\Psi_{\Phi}=\sqrt{q_{[N]}} \,\eta_1\wedge\cdots\wedge\eta_N$ with $(\eta_j)_{j\in [N]}\in\mathcal M_N$ (see  \eqref{def of eta and xi}), so 
$$
\mathcal E^V(\Psi_{\Phi})=q_{[N]}\mathcal E^V(\eta_1\wedge\cdots\wedge\eta_N)=q_{[N]}\mathcal J^V(\eta_1,\cdots,\eta_N)=q_{[N]}E_{[N],n}.
$$
Then by Lemma \ref{lem:weights} (ii), Lemma \ref{seq energy expansion} and Lemma \ref{lem:lower},
\begin{align*}
\mathcal  J^V(\Theta_n)&=\mathcal  J^V(\Phi_n)\ge \sum_{\substack{I\subset[N],\\ I \, \mathrm{admissible}}}q_IE_{I,n} +o_n(1)=\sum_{\substack{I \subsetneq [N],\\ I \, \mathrm{admissible}}}q_IE_{I,n} +q_{[N]}E_{[N],n}+o_n(1)\\
&\ge \Sigma \sum_{\substack{I \subsetneq [N],\\ I \, \mathrm{admissible}}}q_I+\mathcal  E^V(\Psi_{\Phi})+o_n(1)=\big(1-\|\Psi_{\Theta}\|_{L^2(\mathbb R^{3N})}^2\big)\,\Sigma+\mathcal E^V(\Psi_{\Theta})+o_n(1),
\end{align*}
where we used the fact that $\sum_{I\subsetneq[N]}q_I=1-q_{[N]}=1-\|\Psi_{\Theta}\|_{L^2(\mathbb R^{3N})}^2$.
 
\end{proof}

\section{\bf Palais--Smale condition: Proof of Theorem \ref{main thm ps}}\label{proof of thm1}
In this section we prove Theorem~\ref{main thm ps}, that is, $\mathcal J^V$ satisfies the
Palais--Smale condition on the interval $[J^V(N),\Sigma)$. We first show in Lemma \ref{PS weakly conv} that, up to a
subsequence and a fixed rotation of the orbitals, the weak limits $\varphi_j$ of
$\varphi_{j,n}$ are mutually orthogonal and solve the Hartree--Fock equations
$h_\Phi\varphi_j=\mu_j\varphi_j$, so that the results of Section~\ref{sec:config} apply.

 \begin{lem}\label{PS weakly conv}
 Let $\Phi_n=(\varphi_{1,n},\cdots ,\varphi_{N,n})\in\mathcal M_N$ be a Palais--Smale sequence for $ \mathcal  J^V$ at level $c\in\mathbb R$ with multipliers $\mu_{j,n}$ in the sense of
Definition \ref{ps seq def}. Then, after passing to a subsequence and  replacing $\Phi_n$ by $U\Phi_n$ for some fixed $U\in O(N)$ (which is again a Palais--Smale sequence for $ \mathcal  J^V$ on $\mathcal M_N$ at level $c$ with the same multipliers $\mu_{j,n}$, and which we still denote by $\Phi_n$),
 there exist $\varphi_j\in H^1(\mathbb R^3)$ and $\mu_j\in\mathbb R$, $1\le j\le N$, such that
\begin{equation}\label{ps limits}
\varphi_{j,n}\rightharpoonup\varphi_j\ \text{ in }H^1(\mathbb R^3),\ \ \mu_{j,n}\to\mu_j, \ \  \langle\varphi_j,\varphi_k\rangle_{L^2(\mathbb R^3)}=a_j \delta_{jk} \ \text{ and } \ h_\Phi\varphi_j=\mu_j\varphi_j\ \text{ in }H^{-1}(\mathbb R^3)
\end{equation}
for all $1\le j,k\le N$, where  $a_j=\|\varphi_j\|_{L^2(\mathbb R^3)}^2\in[0,1]$  and      $\Phi=(\varphi_1,\cdots,\varphi_N)$.
\end{lem}
 \begin{proof} 
Since $\Phi_n\in\mathcal M_N$ and $ \mathcal  J^V(\Phi_n)\to c$, by Lemma \ref{lem:energy} (i), $\|\varphi_{j,n}\|_{H^{1}(\R^{3})}$ is uniformly bounded in $n$ for all $j$. Also,  since $(h_{\Phi_n}-\mu_{j,n})\varphi_{j,n}\to 0 \textup{ in } H^{-1}(\R^3)$, we have
\begin{align*}
\mu_{j,n}+o_{n}(1)=\langle\varphi_{j,n},h_{\Phi_{n}}\varphi_{j,n}\rangle= \langle\varphi_{j,n} ,(-\Delta+V)\varphi_{j,n}\rangle+\sum_{k=1}^ND(\varphi_{j,n},\varphi_{k,n}).
\end{align*}
Then since $\{\varphi_{j,n}\}_n$ is bounded in $H^1(\R^3)$, by Lemma \ref{bdd sym of mean}, we see that $\mu_{j,n}$ is uniformly bounded in $n$. Hence, we may assume that $\varphi_{j,n}\rightharpoonup \varphi_{j}$ weakly in $H^{1}(\R^{3})$ and $\mu_{j,n}\to \mu_{j}$ as $n\to \infty$. Then since $\|(\mu_{j,n}-\mu_j)\varphi_{j,n}\|_{H^{-1}(\R^3) }\le|\mu_{j,n}-\mu_j|\,\|\varphi_{j,n}\|_{L^2(\R^3)}\to0$, we have 
\begin{equation}\label{approx soln}
    (h_{\Phi_n}-\mu_{j})\varphi_{j,n}\to 0 \ \textup{ in } \  H^{-1}(\R^3).
\end{equation}
Let $\psi\in H^1(\R^3)$ and $r_{j,n}=\varphi_{j,n}-\varphi_{j}$, so that \begin{equation}\label{r weak to 0}
r_{j,n}\rightharpoonup 0  \ \text{ weakly in } \ H^{1}(\R^{3}).
\end{equation}  Then by \eqref{r weak to 0} and Lemma \ref{lem:L32Le} (ii), 
we have $\langle \psi,(-\Delta+V)r_{j,n}\rangle=o_n(1)$.
From this and \eqref{def:h}, we see that  
\begin{equation}\label{HFeqslemc}
    \begin{aligned} \langle\psi,h_{\Phi_{n}}\varphi_{j,n}\rangle &=\langle \psi,(-\Delta+V)\varphi_{j,n}\rangle+\sum_{k=1}^N \Big(\langle w*\varphi_{k,n}^{2},\varphi_{j,n}\psi\rangle_{L^{2}(\R^{3})}-\langle w*(\varphi_{k,n}\varphi_{j,n}),\varphi_{k,n}\psi\rangle_{L^{2}(\R^{3})}\Big)\\
    &=\langle \psi,(-\Delta +V)\varphi_{j}\rangle+\sum_{k=1}^N \Big(\langle w*\varphi_{k,n}^{2},\varphi_{j}\psi\rangle_{L^{2}(\R^{3})}-\langle w*(\varphi_{k,n}\varphi_{j,n}),\varphi_{k}\psi\rangle_{L^{2}(\R^{3})}\Big)\\ &\quad+\sum_{k=1}^N \Big(\langle w* \varphi_{k,n}^{2},r_{j,n}\psi\rangle_{L^{2}(\R^{3})}-\langle w*(\varphi_{k,n}\varphi_{j,n}),r_{k,n}\psi\rangle_{L^{2}(\R^{3})}\Big)+o_n(1).
\end{aligned}
\end{equation}
By Lemma \ref{lem:L32Le} (i),      $\|w*\varphi_{k,n}^{2}\|_{L^{\infty}(\R^{3})}$ and $\|w*(\varphi_{k,n}\varphi_{j,n})\|_{L^{\infty}(\R^{3})}$ are uniformly bounded   in $n$ for all $1\leq j,k\leq N$.       Then by \eqref{r weak to 0} and  Lemma \ref{lem:L32Le} (iii), we obtain 
\begin{align*}
    \langle w* \varphi_{k,n}^{2},r_{j,n}\psi\rangle_{L^{2}(\R^{3})}=o_{n}(1) \ \text{ and } \ \langle w*(\varphi_{k,n}\varphi_{j,n}),r_{k,n}\psi\rangle_{L^{2}(\R^{3})}=o_{n}(1).
\end{align*}
Moreover, by Lemma \ref{lem:L32Le} (i), for $1\leq j\leq N$,  $w*(\varphi_{j}\psi)\in L^{3/2}(\R^{3})+L^{\infty}_{\e}(\R^{3})$, and thus by \eqref{convlution w is even}, \eqref{r weak to 0} and Lemma \ref{lem:L32Le} (ii), we have
\begin{align*}
    \langle w*\varphi_{k,n}^{2},\varphi_{j}\psi\rangle_{L^{2}(\R^{3})}&=\langle w* \varphi_{k}^{2},\varphi_{j}\psi\rangle_{L^{2}(\R^{3})}+2\langle w*(\varphi_{k}r_{k,n}),\varphi_{j}\psi\rangle_{L^{2}(\R^{3})}+\langle w* r_{k,n}^{2},\varphi_{j}\psi\rangle_{L^{2}(\R^{3})}\\&=\langle w*\varphi_{k}^{2},\varphi_{j}\psi\rangle_{L^{2}(\R^{3})}+2\langle \varphi_{k}r_{k,n},w*(\varphi_{j}\psi)\rangle_{L^{2}(\R^{3})}+\langle  r_{k,n}^{2},w*(\varphi_{j}\psi)\rangle_{L^{2}(\R^{3})}\\&=\langle w*\varphi_{k}^{2},\varphi_{j}\psi\rangle_{L^{2}(\R^{3})}+o_{n}(1).
\end{align*}
Similarly,    we see that
\begin{align*}
    \langle w*(\varphi_{k,n}\varphi_{j,n}),\varphi_{k}\psi\rangle_{L^{2}(\R^{3})}&=\langle \varphi_{k,n}\varphi_{j,n},w*(\varphi_{k}\psi)\rangle_{L^{2}(\R^{3})}\\&=\langle \varphi_{k}\varphi_{j},w*(\varphi_{k}\psi)\rangle_{L^{2}(\R^{3})}+\langle \varphi_{k}r_{j,n}+\varphi_{j}r_{k,n},w*(\varphi_{k}\psi)\rangle_{L^{2}(\R^{3})}\\&\quad+\frac{1}{4}\big\langle (r_{k,n}+r_{j,n})^{2}-(r_{k,n}-r_{j,n})^{2},w*(\varphi_{k}\psi)\big\rangle_{L^{2}(\R^{3})}\\&=\langle w*(\varphi_{k}\varphi_{j}),\varphi_{k}\psi\rangle_{L^{2}(\R^{3})}+o_{n}(1),
\end{align*}
where we used $r_{k,n}r_{j,n}=\frac{1}{4}((r_{k,n}+r_{j,n})^{2}-(r_{k,n}-r_{j,n})^{2})$. Combining these results with \eqref{approx soln} and \eqref{HFeqslemc},  
\begin{equation*}
    \mu_{j}\langle \psi, \varphi_{j}\rangle_{L^{2}(\R^{3})}=\langle\psi,(-\Delta+V)\varphi_{j}\rangle+\sum_{k=1}^N (\langle w*\varphi_{k}^{2},\varphi_{j}\psi\rangle_{L^{2}(\R^{3})}-\langle w*(\varphi_{k}\varphi_{j}),\varphi_{k}\psi\rangle_{L^{2}(\R^{3})}),
\end{equation*}
which implies that    $\varphi_{j}$ satisfies $h_{\Phi}\varphi_{j}=\mu_{j}\varphi_{j}$, where  $1\leq j\leq N$ and $\Phi=(\varphi_1,\cdots,\varphi_N)$.

It remains to choose a fixed $U\in O(N)$ such that the weak limits of $U\Phi_n$ are mutually
orthogonal,   $U\Phi_n$ is still a Palais--Smale sequence with the same multipliers
$\mu_{j,n}$, and its weak limits   solve the Hartree--Fock equations.
Since $h_\Phi$ is symmetric, we have for all $1\le j,k\le N$,
\[
\mu_j\langle\varphi_j,\varphi_k\rangle_{L^2(\R^3)}
=\langle\varphi_k,h_\Phi\varphi_j\rangle=\langle\varphi_j,h_\Phi\varphi_k\rangle
=\mu_k\langle\varphi_j,\varphi_k\rangle_{L^2(\R^3)},
\]
which implies that
\begin{equation}\label{ortho if diff}
\langle\varphi_j,\varphi_k\rangle_{L^2(\R^3)}=0\quad\text{if }\mu_j\ne\mu_k.
\end{equation}
  Let $\nu_1,\cdots,\nu_m$ be the distinct values among $\mu_1,\cdots,\mu_N$ and set 
  $$
  C_\ell:=\{j\in[N]:\mu_j=\nu_\ell\} \ \ (1\le \ell \le m),
  $$
  so that $[N]$ is the disjoint union of $C_1,\cdots,C_m$. For each $\ell$, the   matrix $\big(\langle\varphi_j,\varphi_k\rangle_{L^2(\R^3)}\big)_{j,k\in C_\ell}$ is real and symmetric, hence there is an orthogonal matrix $U^{(\ell)}=(U^{(\ell)}_{jk})_{j,k\in C_\ell}\in O(|C_\ell|)$ diagonalizing the   matrix $\big(\langle\varphi_j,\varphi_k\rangle_{L^2(\R^3)}\big)_{j,k\in C_\ell}$. We define $U=(U_{jk})_{j,k\in[N]}\in O(N)$ by
$$U_{jk}:=\begin{cases}U^{(\ell)}_{jk}&\text{if }j,k\in C_\ell\text{ for some }1\le\ell\le m,\\[2pt]0&\text{otherwise},\end{cases}$$ and set
$$\widetilde\varphi_{j,n}:=\sum_{k=1}^NU_{jk}\varphi_{k,n},\ \ \widetilde\varphi_j:=\sum_{k=1}^NU_{jk}\varphi_k \ \text{ for  } \  1\le j\le N,$$
that is, $\widetilde\Phi_n:=U\Phi_n$ and $\widetilde\Phi:=U\Phi$.  Since $U\in O(N)$, $\widetilde\Phi_n\in\mathcal M_N$. We prove that $\{\widetilde\varphi_j\}_{j=1}^N$ is orthogonal in $L^2(\R^3)$. Indeed, if $j,k\in C_\ell$ with $j\ne k$, this follows from the
choice of $U^{(\ell)}$. If $j\in C_\ell$ and $k\in C_{\ell'}$ with $\ell\ne\ell'$, then
$\widetilde\varphi_j$ and $\widetilde\varphi_k$ are linear combinations of
$\{\varphi_i\}_{i\in C_\ell}$ and $\{\varphi_i\}_{i\in C_{\ell'}}$, respectively, and these two
families are orthogonal to each other by \eqref{ortho if diff}.
This proves that $\langle \widetilde\varphi_{j},\widetilde\varphi_{k}\rangle_{L^2(\mathbb R^3)}=\|\widetilde\varphi_{j}\|_{L^2(\R^3)}^2 \delta_{jk}$. 
Moreover, we have  
$$
\widetilde\varphi_{j,n}\rightharpoonup \widetilde\varphi_{j}\ \text{ in } \ H^1(\mathbb R^3),  \ \mu_{j,n}\to\mu_j \ \text{ and }      \   \|\widetilde\varphi_j\|_{L^2(\R^3)}^2\le\liminf_{n\to \infty}\|\widetilde\varphi_{j,n}\|_{L^2(\R^3)}^2=1.
$$ 
 Since 
 $$
\sum_{j=1}^N\widetilde\varphi_{j,n}(x)\widetilde\varphi_{j,n}(y)=\sum_{j,k,l=1}^NU_{jk}U_{jl}\varphi_{k,n}(x)\varphi_{l,n}(y)=\sum_{k,l=1}^N(U^{\mathsf T} U)_{kl}\varphi_{k,n}(x)\varphi_{l,n}(y)=\sum_{j=1}^N\varphi_{j,n}(x)\varphi_{j,n}(y),
$$
we have
$h_{\widetilde\Phi_n}=h_{\Phi_n}$    and $\mathcal J^V(\widetilde\Phi_n)=\mathcal J^V(\Phi_n)$, and similarly $h_{\widetilde\Phi}=h_\Phi$. Fix $1\le j\le N$ and let $\ell$ be such that $j\in C_\ell$. Since $U_{jk}=0$ if $k\not\in C_\ell$, it holds that as $n\to \infty$,
$$
\sum_{k=1}^NU_{jk}(\mu_{k,n}-\mu_{j,n})\varphi_{k,n}=\sum_{k\in C_\ell} U_{jk}(\mu_{k,n}-\mu_{j,n})\varphi_{k,n}=\sum_{k\in C_\ell} U_{jk}(\mu_{k }-\mu_{j }+o_n(1))\varphi_{k,n}\to 0 \text{ in } H^1(\R^3),
$$  
hence in $H^{-1}(\R^3)$.
Then we see that $\widetilde\Phi_n\in\mathcal M_N$ is a
  Palais--Smale sequence for $\mathcal  J^V$ at level $c\in \R$ with multipliers $\mu_{j,n}\in\R$ because $\mathcal  J^V(\widetilde\Phi_n)=\mathcal  J^V(\Phi_n)\to c$ and
$$
  (h_{\widetilde\Phi_n}-\mu_{j,n})\widetilde\varphi_{j,n}=\sum_{k=1}^N\Big(U_{jk}(h_{ \Phi_n}-\mu_{k,n})\varphi_{k,n}+U_{jk}(\mu_{k,n}-\mu_{j,n})\varphi_{k,n}\Big)\to 0 \ \textup{ in } \ H^{-1}(\R^3).
$$
Also, we have
$$
h_{\widetilde\Phi}\widetilde\varphi_{j}=\sum_{k=1}^NU_{jk} h_{\Phi}\varphi_{k}=\sum_{k\in C_\ell} U_{jk}\mu_{k}\varphi_{k}=\nu_{\ell} \sum_{k\in C_\ell} U_{jk}\varphi_{k}=\mu_{j}\widetilde\varphi_{j}.
$$  
Replacing $\Phi_n,\Phi$ by $\widetilde\Phi_n,\widetilde\Phi$   gives the lemma with $a_j =\|\widetilde\varphi_j\|^2_{L^2}$.
\end{proof}

 From now on we assume that $\Phi_n=(\varphi_{1,n},\cdots,\varphi_{N,n})\in \mathcal M_N$ is a Palais--Smale sequence for $ \mathcal  J^V$ at level
$c\in\mathbb R$ with multipliers $\mu_{j,n}$, and that \eqref{ps limits} holds. By
Lemma~\ref{PS weakly conv}, this can always be achieved after passing to a subsequence and
applying a fixed rotation $U\in O(N)$. Since \eqref{ps limits} contains \eqref{hf seq}, all
the results of Section~\ref{sec:config} remain valid.

\begin{lem}\label{lem:pieces}
 Let $\Phi_n=(\varphi_{1,n},\cdots,\varphi_{N,n})\in \mathcal M_N$ be a Palais--Smale sequence for $ \mathcal  J^V$ at level
$c\in\mathbb R$ with multipliers $\mu_{j,n}$ such that \eqref{ps limits} holds. With the notation of \eqref{pieces}, the following hold.
\begin{enumerate}[(i)] 
\item  for every $j\in A$,
\begin{equation*}
T_j+\sum_{k\in A,  k\ne j}a_kD_{jk}=\mu_j ;
\end{equation*}
\item  for every $1\leq j\leq N$, 
\begin{equation}\label{r EL bilinear form}
\|\nabla r_{j,n}\|_{L^{2}(\R^{3})}^2+\sum_{k\in [N], k\ne j}D(r_{j,n},r_{k,n})=\mu_jb_j+o_n(1). 
\end{equation}
 Moreover, if $j\notin B$, then $r_{j,n}\to0$ in $H^1(\mathbb R^3)$ as $n\to \infty$, and 
  if $j\in B$, then
\begin{equation*}
T'_{j,n}+\sum_{k\in B,  k\ne j}b_kD'_{jk,n}=\mu_j+o_n(1).
\end{equation*}  
\end{enumerate}
\end{lem}
\begin{proof} 
\noindent{\bf (i)}.
 Since $h_\Phi\varphi_j=\mu_j\varphi_j$ in  $H^{-1}(\mathbb R^3)$, we see that 
\begin{align}\label{ELpieces}
    \mu_j\|\varphi_j\|_{L^2(\R^3)}^2=\langle \varphi_j,h_\Phi \varphi_j\rangle=\langle\varphi_{j }, (-\Delta +V)\varphi_{j }\rangle+\sum_{k=1}^N  D(\varphi_j,\varphi_k)
\end{align}
for $1\leq j\leq N$. Moreover, if $j\in A$, then dividing both sides of \eqref{ELpieces} by $a_{j}=\|\varphi_j\|_{L^2(\R^3)}^2>0$, we obtain
$$
\mu_{j}=T_{j}+\sum_{k\in A, k\not=j} a_{k}D_{jk}.
$$

\noindent{\bf (ii)}. Since $\varphi_{j,n}\rightharpoonup\varphi_j$ weakly in $H^1(\mathbb R^3)$, $ (h_{\Phi_n}-\mu_{j,n})\varphi_{j,n}\to0$ in $H^{-1}(\R^3)$ and $\mu_{j,n}=\mu_j+o_n(1)$, by \eqref{ELpieces} and Lemma \ref{lem:split} (i) and (ii), we have for $1\leq j\leq N$, 
\begin{align*}
\mu_j +o_n(1)&=\mu_{j,n} +o_n(1)=\langle \varphi_{j,n},h_{\Phi_n} \varphi_{j,n}\rangle\\
&=\langle\varphi_{j,n}, (-\Delta +V)\varphi_{j,n}\rangle+\sum_{k=1}^N  D(\varphi_{j,n},\varphi_{k,n})\\
&=\langle\varphi_{j }, (-\Delta +V)\varphi_{j }\rangle+ \sum_{k=1}^ND(\varphi_{j },\varphi_{k })+\|\nabla r_{j,n}\|_{L^2(\R^3)}^2+ \sum_{k=1}^N D(r_{j,n},r_{k,n})+o_n(1)\\
&=\mu_ja_j+\|\nabla r_{j,n}\|_{L^2(\R^3)}^2+\sum_{k\in [N], k\ne j}D(r_{j,n},r_{k,n})+o_n(1),
\end{align*} 
  which proves \eqref{r EL bilinear form}.
Note that   by \eqref{r l2 vanish}, \eqref{pair energy vanish1} and \eqref{r EL bilinear form},  if $j\notin B$, $r_{j,n}\to0$ in $H^1(\mathbb R^3)$ as $n\to \infty$, and for $j\in B$,
$$
T'_{j,n}+\sum_{k\in B,  k\ne j}b_kD'_{jk,n}=\mu_j+o_n(1).
$$
\end{proof}

\begin{proof}[Proof of Theorem \ref{main thm ps}]
Let $\Phi_n\in \mathcal M_N$ be a Palais--Smale sequence for $ \mathcal  J^V$ at level $c<\Sigma$. By Lemma~\ref{PS weakly conv},
after passing to a subsequence and applying a fixed rotation $U\in O(N)$, we may assume  \eqref{ps limits}. We first claim that $B=\emptyset$, that is,
$$
a_{j}=\|\varphi_{j}\|_{L^{2}(\R^{3})}^{2}=1 \ \text{ for all } \ 1\leq j\leq N.
$$
 To the contrary, suppose $b_{j_{0}}=1-a_{j_{0}}>0$ for some $j_0\in [N]$. We claim that
\begin{equation}\label{enequi}
    \sum_{\substack{I\subset[N], I\ni j_0,\\ I \, \mathrm{admissible}}}q_IE_{I,n}=\frac{a_{j_0}}{b_{j_0}}\sum_{\substack{I\subset[N], j_0\not\in I ,\\ I \, \mathrm{admissible}}}q_IE_{I,n}+o_n(1).
\end{equation}
 If $a_{j_0}=0$, no admissible configuration contains $j_0$ and both sides of \eqref{enequi} vanish; hence we may assume $j_0\in A\cap B$. Let $I$ be an admissible configuration.
We observe  that
\begin{align*}
E_{I,n}&= \begin{cases}T_{j_0}+\sum_{ {k\in I, k\neq j_0 }}D_{j_0k}    +Q_I  &\textup{ if } j_0\in I, \\
 T_{j_0,n}'+\sum_{ {k\in [N]\setminus (I\cup\{j_0\}) }}D_{j_0k,n}'+Q_I' &\textup{ if } j_0\in [N]\setminus I,
\end{cases} 
\end{align*}
where 
\begin{align*}
Q_I&:=\sum_{j\in I\setminus \{j_0\}}T_j+\sum_{\substack{j<k\\ j,k\in I\setminus \{j_0\}}}D_{jk}
+\sum_{j\in [N]\setminus I}T'_{j,n}+\sum_{\substack{j<k\\ j,k\in [N]\setminus I}}D'_{jk,n},\\
Q_I'&:=\sum_{j\in [N]\setminus (I\cup \{j_0\})}T_{j,n}'+\sum_{\substack{j<k\\ j,k\in [N]\setminus (I\cup \{j_0\})}}D_{jk,n}'
+\sum_{j\in I}T_j+\sum_{\substack{j<k\\ j,k\in I}}D_{jk}.
\end{align*}
Here we used the symmetry $D_{jk}=D_{kj}$ and $D'_{jk,n}=D'_{kj,n}$, so that
$$
\sum_{\substack{j_0<k\\  k\in I}}D_{j_0k}+\sum_{\substack{j<j_0\\ j \in I}}D_{jj_0}=\sum_{ {k\in I, k\neq j_0 }}D_{j_0k}  \  \textup{ and  } \ \sum_{\substack{j_0<k\\  k\in [N]\setminus I}}D'_{j_0k,n}+\sum_{\substack{j<j_0\\ j \in [N]\setminus I}}D'_{jj_0,n}=\sum_{ {k\in [N]\setminus (I\cup \{j_0\}) }}D_{j_0k,n}'.
$$ 
Then by Lemma \ref{lem:weights} (ii) and Lemma \ref{lem:pieces} (i), interchanging the order of summation,
\begin{align*}
\sum_{\substack{I\subset[N], I\ni j_0,\\ I \, \mathrm{admissible}}}q_I \Big(T_{j_0}+\sum_{ {k\in I, k\neq j_0 }}D_{j_0k} \Big)&=a_{j_0}T_{j_0}+\sum_{k\in A, k\neq j_0}\sum_{\substack{I\subset[N], I\supset \{j_0,k\},\\ I \, \mathrm{admissible}}}q_ID_{j_0k}\\
&=a_{j_0}\Big(T_{j_0}+\sum_{k\in A, k\neq j_0} a_kD_{j_0 k}\Big)=a_{j_0}\mu_{j_0}
\end{align*}
and
\begin{align*}
\sum_{\substack{I\subset[N],I\ni j_0,\\ I \, \mathrm{admissible}}}q_IQ_I&=\sum_{\substack{I\subset[N],I\ni j_0,\\ I \, \mathrm{admissible}}}q_I\Big(\sum_{j\in I\setminus \{j_0\}}T_j+\sum_{\substack{j<k\\ j,k\in I\setminus \{j_0\}}}D_{jk}
+\sum_{j\in [N]\setminus I}T'_{j,n}+\sum_{\substack{j<k\\ j,k\in [N]\setminus I}}D'_{jk,n}\Big)\\
&=\sum_{j\in A\setminus\{ j_0\} }\sum_{\substack{I\subset[N], I\supset\{ j_0,  j\},\\ I \, \mathrm{admissible}}}q_IT_j+\sum_{\substack{j<k\\ j,k\in A\setminus\{ j_0\} }}\sum_{\substack{I\subset[N], I\supset \{j_0,j,k\},\\ I \, \mathrm{admissible}}}q_ID_{jk}\\
&\quad +\sum_{j\in B\setminus \{j_0\}}\sum_{ \substack{I\subset [N], I\ni j_0, I\cap\{j\}=\emptyset,\\  I \, \mathrm{admissible}}  }q_IT'_{j,n}+\sum_{\substack{j<k\\ j,k\in B\setminus \{j_0\}  }}\sum_{\substack{I\subset [N],  I\ni j_0, I\cap \{j,k\}=\emptyset\\  I \, \mathrm{admissible}}}q_ID_{jk,n}'\\
&=a_{j_0}\Big(\sum_{j\in A\setminus\{ j_0\} }a_jT_j+\sum_{\substack{j<k\\ j,k \in A\setminus\{ j_0\}  }}a_ja_kD_{jk} +\sum_{j\in B\setminus\{ j_0\}}b_jT'_{j,n}+\sum_{\substack{j<k\\ j,k\in B\setminus\{ j_0\} }}b_jb_kD_{jk,n}'\Big).
\end{align*}
Hence  we see that
\begin{equation}\label{home j0}
\begin{aligned}
\sum_{\substack{I\subset[N], I\ni j_0\\ I \, \mathrm{admissible}}}q_IE_{I,n}
=a_{j_0}\Big(\mu_{j_0}+\sum_{j\in A\setminus\{ j_0\} }a_jT_j+\sum_{\substack{j<k\\ j,k \in A\setminus\{ j_0\}  }}a_ja_kD_{jk} +\sum_{j\in B\setminus\{ j_0\}}b_jT'_{j,n}+\sum_{\substack{j<k\\ j,k\in B\setminus\{ j_0\} }}b_jb_kD_{jk,n}'\Big).
\end{aligned}
\end{equation}
Similarly, by Lemma \ref{lem:weights} (ii)  and Lemma \ref{lem:pieces} (ii), interchanging the order of summation,
\begin{align*}
\sum_{\substack{I\subset[N], j_0\not\in I ,\\ I \, \mathrm{admissible}}}q_I\Big(T_{j_0,n}'+\sum_{ {k\in [N]\setminus (I\cup \{j_0\}) }}D_{j_0k,n}'\Big)&=b_{j_0}T_{j_0,n}'+\sum_{k\in B\setminus\{  j_0\}}\sum_{\substack{I\subset[N], I\cap \{j_0,k\}=\emptyset,\\ I \, \mathrm{admissible}}}q_I D_{j_0k,n}'\\
&=b_{j_0}\Big(T_{j_0,n}'+\sum_{k\in B\setminus\{  j_0\}}b_k  D_{j_0k,n}'\Big)=b_{j_0}\mu_{j_0}+o_n(1),
\end{align*} 
and
\begin{align*}
\sum_{\substack{I\subset[N], j_0\not\in I ,\\ I \, \mathrm{admissible}}} q_I Q_I'=b_{j_0}\Big(\sum_{j \in B\setminus\{ j_0\} }b_jT_{j,n}'+\sum_{\substack{j<k\\ j,k \in B\setminus\{ j_0\}}}b_jb_kD_{jk,n}' +\sum_{j\in A\setminus\{ j_0\}}a_jT_{j}+\sum_{\substack{j<k\\ j,k\in A\setminus\{ j_0\} }}a_ja_kD_{jk}\Big).
\end{align*}
Hence  we obtain
\begin{equation}\label{apwa j0}
\begin{aligned}
\sum_{\substack{I\subset[N], j_0\not\in I ,\\ I \, \mathrm{admissible}}}q_IE_{I,n} &=b_{j_0}\Big(\mu_{j_0}+\sum_{j \in B\setminus\{ j_0\} }b_jT_{j,n}'+\sum_{\substack{j<k\\ j,k \in B\setminus\{ j_0\}}}b_jb_kD_{jk,n}'\\
&\quad  +\sum_{j\in A\setminus\{ j_0\}}a_jT_{j}+\sum_{\substack{j<k\\ j,k\in A\setminus\{ j_0\} }}a_ja_kD_{jk}\Big)+o_n(1).
\end{aligned}
\end{equation}
Combining \eqref{home j0} and \eqref{apwa j0}, we prove the claim \eqref{enequi}. Therefore, by \eqref{enequi}, Lemma  \ref{seq energy expansion}, Lemma  \ref{lem:lower} and Lemma  \ref{lem:pieces} (ii), 
\begin{align*}
 \mathcal J^V(\Phi_n)&=\sum_{\substack{I\subset[N],\\ I \, \mathrm{admissible}}}q_IE_{I,n}+o_{n}(1)=\sum_{\substack{I\subset[N], I\ni j_0\\ I \, \mathrm{admissible}}}q_IE_{I,n}+\sum_{\substack{I\subset[N], j_0\not\in I ,\\ I \, \mathrm{admissible}}}q_IE_{I,n}+o_{n}(1)\\
&= b_{j_0}^{-1}\sum_{\substack{I\subset[N], j_0\not\in I ,\\ I \, \mathrm{admissible}}}q_IE_{I,n}+o_n(1)\ge \Sigma   b_{j_0}^{-1}\sum_{\substack{I\subset[N], j_0\not\in I ,\\ I \, \mathrm{admissible}}}q_I+o_n(1)=\Sigma+o_n(1),
\end{align*}
where we used $\sum_{\substack{I\subset[N], j_0\not\in I ,\\ I \, \mathrm{admissible}}}q_{I}=b_{j_0}$ (see Lemma \ref{lem:weights} (ii)). This contradicts the fact that $\mathcal J^V(\Phi_n) \to c<\Sigma$. Hence $b_j=0$, i.e. $a_j=1$  for all $1\le j\le N$.

Next, we show that $\varphi_{j,n}\to \varphi_{j}$ in $H^{1}(\R^{3})$ as $n\to \infty$, up to a subsequence. Since $b_j=0$ for all $1\le j\le N$, that is, $B=\emptyset$, Lemma \ref{lem:pieces} (ii) yields $r_{j,n}\to0$ in $H^1(\R^3)$, i.e. $\varphi_{j,n}\to\varphi_j$ in $H^1(\R^3)$ as $n\to \infty$ for all $j$.

It remains to return to the original sequence, which we denote by $\Phi_n^{\mathrm o}=(\varphi^{\mathrm o}_{1,n}, \cdots, \varphi^{\mathrm o}_{N,n})$; thus the sequence treated above is $\Phi_n=U\Phi_n^{\mathrm o}$ for a fixed $U\in O(N)$ (see Lemma \ref{PS weakly conv}). Since $\Phi_n\to\Phi$ strongly in $(H^1(\R^3))^N$, we see that  $\Phi_n^{\mathrm o}=U^{\mathsf T}\Phi_n\to U^{\mathsf T}\Phi=:\widetilde\Phi$ strongly  in $(H^1(\R^3))^N$, and $\widetilde\Phi\in\mathcal M_N$. By the continuity of $\mathcal J^V$  (see \eqref{Vestlemc} and Lemma \ref{lem:D}), $\mathcal J^V(\widetilde\Phi)=\lim_{n\to \infty}\mathcal J^V(\Phi_n^{\mathrm o})=c$. 
Finally, since $U$ is block-diagonal with respect to the level sets of $(\mu_j)_{j\in [N]} $ (see the proof of
Lemma~\ref{PS weakly conv}), so is $U^{\mathsf T}$, and the same computation as at the end of that proof
gives $h_{\widetilde\Phi}=h_\Phi$ and $h_{\widetilde\Phi}\widetilde\varphi_j=\mu_j\widetilde\varphi_j$ for all
$1\le j\le N$, which is \eqref{HF}. 

The last assertion $\Psi_{\Phi_{n}}\to \Psi_{\Phi}$ in $H^{1}(\R^{3N})$ directly follows from the multilinearity of the Slater determinant (see the proof of Lemma \ref{critical pt hf eq} (i)) and $\varphi_{j,n}\to \varphi_{j}$ in $H^{1}(\R^{3})$. This completes the proof.
\end{proof}

\section{\bf Existence of critical points: Proof of Theorems \ref{thmminmax} and  \ref{thmpotential} }\label{section proof of thm 1.4}
In this section we prove Theorems \ref{thmminmax} and  \ref{thmpotential}, following the strategy of \cite[Sections 3–5]{Lewin18}. The main ingredients are the Palais--Smale condition of Theorem \ref{main thm ps} and the lower bound of Corollary \ref{lower bdd of hf energy for any weak conv seq}, which replace \cite[Theorem 2]{Lewin18} and \cite[(2.1)]{Lewin18} and do not require $w\ge0$. We start with the basic properties of the min--max levels. Parts (i) and (ii) are contained in \cite[Lemma 3]{Lewin18}, and their proofs do not use the sign of $w$. Part (iii) replaces \cite[Lemma 3 (iv)]{Lewin18}, which states that $\lim_{k\to\infty}c_k^V(N)=J^V(N-1)$ when $w\ge0$.
\begin{lem}\label{lem:minimax}
    Assume that  $V,w\in L^{3/2}(\R^3)+L^\infty_\epsilon(\R^3)$ are real-valued functions with $w$ even. Then we have
    \begin{enumerate}
        \item[(i)] $c_{1}^{V}(N)=J^{V}(N)$;
        \item[(ii)] $c_{k}^{V}(N)\leq c_{k+1}^{V}(N)\leq J^{V}(N-1)$ for all $k\ge 1$;
        \item[(iii)] $\lim_{k\to\infty} c_{k}^{V}(N)\geq \Sigma$.
    \end{enumerate}
\end{lem}
\begin{proof} (i) and (ii) are \cite[Lemma 3 (i)–(iii)]{Lewin18}, whose proofs do not use the sign of $w$. It remains to prove (iii).
For $k\ge1$, define
\[
  b_k^V(N):=\inf_{\substack{F\subset\mathcal M\ \text{compact}, \\ F=-F, \gamma(F)\ge k}} \sup_{\Psi\in F}\mathcal E^V(\Psi),
\]
where $\gamma(F)$ denotes the Krasnosel'skii genus of a closed symmetric set
$F\subset\bigwedge_1^N H^1(\mathbb R^3)$ \cite[Chapter~II, Definition~5.1]{Struwe}, namely
\[
  \gamma(F):=\inf\big\{j\ge 1 \ :\  \text{there exists a continuous odd map } f:F\to \mathbb{S}^{j-1}\big\},
  \ \ \gamma(\emptyset):=0,\ \  \inf\emptyset:=+\infty .
\]
Note that every compact $F\subset\mathcal M$ with $F=-F$ is a closed symmetric subset of
$\bigwedge_1^N H^1(\mathbb R^3)$, and $0\notin F$ since $\|\Psi\|_{L^2(\R^{3N})}=1$ on $\mathcal M$;
hence $\gamma(F)$ is well defined (see \cite[Chapter~II, Proposition 5.4]{Struwe}).
 Since $b_k^V(N)\le c_k^V(N)$ (see \cite[Remark 4]{Lewin18}) and $c_k^V(N)$ is nondecreasing, it suffices to show $\liminf_{k\to \infty}b_k^V(N)\ge\Sigma$. Exactly as in  \cite[Lemma 3 (iv)]{Lewin18}, the intersection property of the genus gives $\widetilde{\Psi}_k\in\mathcal M$ with $\mathcal E^V(\widetilde{\Psi}_k)\le b_k^V(N)+1/k$ and $\widetilde{\Psi}_k\rightharpoonup0$ weakly in $H^1(\mathbb R^{3N})$. The only difference is the last step: instead of \cite[(2.1)]{Lewin18}, which requires $w\ge0$, we apply the general lower bound   Corollary \ref{lower bdd of hf energy for any weak conv seq}   with $\Psi_\Theta=0$.
Indeed, write $\widetilde\Psi_k=\Psi_{\Theta_k}$ with
$\Theta_k=(\theta_{1,k},\cdots,\theta_{N,k})\in\mathcal M_N$. Since
$\mathcal E^V(\widetilde\Psi_k)\le b_k^V(N)+1/k\le J^V(N-1)+1$, the sequence $\Theta_k$ is
bounded in $(H^1(\R^3))^N$ by Lemma~\ref{lem:energy}~(i). Passing to a subsequence, we may assume that
$\theta_{j,k}\rightharpoonup\theta_j$ weakly in $H^1(\R^3)$ for all $1\le j\le N$. Then
$\Psi_{\Theta_k}\rightharpoonup\Psi_\Theta$ weakly in $H^1(\R^{3N})$, where
$\Theta:=(\theta_1,\cdots,\theta_N)$, and hence $\Psi_\Theta=0$. Then Corollary~\ref{lower bdd of hf energy for any weak conv seq}    gives
$\liminf_{k\to\infty}\mathcal E^V(\widetilde\Psi_k)\ge\Sigma$, and hence $\liminf_{k\to \infty}b_k^V(N)\ge\Sigma$.
\end{proof}

\begin{proof}[Proof of Theorem \ref{thmminmax}] We first show that $\mathcal E^V|_{\mathcal M}$ satisfies a Palais--Smale condition at every level $c<\Sigma$, that is, if  
$\{\Psi_n\}_{n=1}^\infty\subset\mathcal M$ satisfies 
$$\mathcal E^V(\Psi_n)\to c<\Sigma \ \ \text{ and }\ \  \|d (\mathcal E^V|_{\mathcal M}) (\Psi_n)\|_{(T_{\Psi_n}\mathcal M)^*}=\sup_{\substack{\Theta\in T_{\Psi_n}\mathcal M\\ \|\Theta\|_{H^1(\R^{3N})}=1}}|\mathrm{d}\mathcal E^V (\Psi_n)[\Theta]|\to0,
$$
 then $\{\Psi_n\}_{n=1}^\infty$ has a strongly convergent subsequence in $H^1(\R^{3N})$.
We write $\Psi_n=\Psi_{\Phi_n}$ with $\Phi_n=(\varphi_{1,n},\cdots,\varphi_{N,n})\in\mathcal M_N$. Note that by Lemma~\ref{lem:energy} (i) and the assumption $\mathcal E^V(\Psi_n)\to c$, we see that $\sup_{n}\|\varphi_{j,n}\|_{H^1(\R^3)}<\infty$ for any $1\le j\le N$.  Then since $\|d (\mathcal E^V|_{\mathcal M}) (\Psi_n)\|_{(T_{\Psi_n}\mathcal M)^*}\to0$, by \eqref{distance hphi from projection},
\[
h_{\Phi_n}\varphi_{j,n}-\sum_{k=1}^N\Lambda^n_{jk}\varphi_{k,n}\to0\ \text{ in }H^{-1}(\R^3)
\quad\text{for all }1\le j\le N,
\]
where $\Lambda^n_{jk}:=\langle\varphi_{k,n},h_{\Phi_n}\varphi_{j,n}\rangle$ is symmetric and
bounded in $n$ (see Lemma \ref{bdd sym of mean}). Up to a subsequence, $\Lambda^n=(\Lambda^n_{jk})_{j,k\in[N]}\to\Lambda$.
Let $U\in O(N)$ be such that $U\Lambda U^{\mathsf T}=\mathrm{diag}(\mu_1,\cdots,\mu_N)$. Since
$h_{U\Phi_n}=h_{\Phi_n}$, $\Psi_{U\Phi_n}=\Psi_{\Phi_n}$ and $\|\varphi_{k,n}\|_{H^{-1}(\R^3)}\le1$,
the sequence $U\Phi_n\in \mathcal M_N$ is a Palais--Smale sequence for $ \mathcal  J^V$ in the sense of
Definition \ref{ps seq def} with multipliers $\mu_{j,n}=\mu_j$ because $ \mathcal  J^V(U\Phi_n)=\mathcal E^V(\Psi_{U\Phi_n})=\mathcal E^V(\Psi_{\Phi_n})=\mathcal  J^V( \Phi_n)$,
$$
h_{\Phi_n}(U\Phi_n)_j-\sum_k(U\Lambda^nU^{\mathsf T})_{jk}(U\Phi_n)_k\to0 \text{ and } \sum_k\big[(U\Lambda^nU^{\mathsf T})_{jk}-\mu_j\delta_{jk}\big](U\Phi_n)_k\to0 \text{ in } H^{-1}(\R^3).
$$  Hence, by Theorem~\ref{main thm ps}, 
$\Psi_n$ converges in $H^1(\R^{3N})$ up to a subsequence.

Since $\mathcal E^V|_{\mathcal M}$ satisfies a Palais--Smale condition at every level $c<\Sigma$, applying \cite[Theorem 4]{Gho91} and Lemma \ref{critical pt hf eq} (ii), we see that there exists a critical point $\Psi_\Phi$ with $\Phi=(\varphi_1,\cdots,\varphi_N)\in\mathcal M_N$ at the level $c_k^V(N)$ and the  Morse index  of $\mathcal E^V|_{\mathcal M}$ at $\Psi_\Phi$ is at most $k-1$, and $\Phi$ solves the Hartree--Fock equations \eqref{HF}.

Next, we show that $\mu_{j}<0$ for all $1\leq j\leq N$. By testing \eqref{HF} against $\varphi_{j}$ and using \eqref{def:h},
$$
\mu_j=\langle \varphi_j, h_\Phi \varphi_j\rangle= \langle \varphi_{j},(-\Delta+V)\varphi_{j}\rangle+\sum_{1\leq i\leq N, i\not=j} D(\varphi_{i},\varphi_{j}).
$$
Since $\{\varphi_i\}_{i\in[N]\setminus\{j\}}\in\mathcal M_{N-1}$, by \eqref{def:J} and \eqref{J minimization}, we have
\begin{align*}
    c_{k}^{V}(N)&=\mathcal E^V(\Psi_\Phi)=\sum_{i=1}^N\langle \varphi_{i},(-\Delta+V)\varphi_{i}\rangle+\sum_{1\leq i<l\leq N}D(\varphi_{i},\varphi_{l})\\
&=\mathcal  J^V\big(\{\varphi_{i}\}_{i\in [N]\setminus \{j\}}\big)+\langle \varphi_{j},(-\Delta+V)\varphi_{j}\rangle+\sum_{1\leq i\leq N, i\not=j} D(\varphi_{i},\varphi_{j})\geq J^{V}(N-1)+\mu_{j}.
\end{align*}
Moreover, $J^0(1)=0$ by Lemma \ref{lem:energy} (ii), so that $J^V(N-1)=J^V(N-1)+J^0(1)\ge\Sigma$ by the definition  of $\Sigma$ (see \eqref{def:Sigma}). Hence $\mu_j\le c_k^V(N)-\Sigma<0$ for all $1\le j\le N$.

We claim that $\mu_j\le\lambda_{N+k-1}(h_\Phi^{(j)})$ for   $1\le j\le N$. Contrary to the claim, assume that for some $1\le j\le N$,
$$ 
\mu_j>\lambda_{N+k-1}(h_\Phi^{(j)}).
$$
Then by the definition of $\lambda_{N+k-1}(h_\Phi^{(j)})$, there exists $W\subset H^1(\R^3)$ such that  $\text{dim}(W)=N+k-1$ and
$
\langle u, h_\Phi^{(j)}u\rangle<\mu_j
$
for all $u\in W$ with $\|u\|_{L^2(\R^3)}=1$. Let 
$$
X:=W\oplus \R\varphi_j \ \text{ and } \ X'=X\cap \big(\text{span}\{\varphi_1,\cdots ,\varphi_N\}\big)^\perp,
$$
where $\perp$ denotes the orthogonal complement in $L^2(\R^3)$.
Since $h_\Phi^{(j)}\varphi_j=h_\Phi \varphi_j=\mu_j\varphi_j$, we have $\varphi_j\notin W$. Then it holds that  
$$
\text{dim}(X)=N+k \ \text{ and } \  \text{dim}(X')\ge k.  
$$
Let $\psi=u+c\varphi_j\in X'\setminus \{0\}$ with $u\in W$ and $c\in \R$. Then we deduce that $u\neq 0$ because $0\neq \psi\in \big(\text{span}\{\varphi_1,\cdots ,\varphi_N\}\big)^\perp$. Since  $h_\Phi^{(j)}$ is symmetric, $h_\Phi^{(j)}\varphi_j= \mu_j\varphi_j$ and $
\langle u, h_\Phi^{(j)}u\rangle<\mu_j\|u\|_{L^2(\R^3)}^2
$, we obtain
$$
\langle \psi, (h_\Phi^{(j)}-\mu_j)\psi\rangle=\langle u, (h_\Phi^{(j)}-\mu_j)u\rangle<0 \text{ for all }\psi\in X'\setminus \{0\}.
$$
Then since $\psi\in \big(\text{span}\{\varphi_1,\cdots ,\varphi_N\}\big)^\perp$, $\Psi_\Phi$ is a critical point of $\mathcal E^V|_{\mathcal M}$ and $\Phi$ satisfies
the Hartree--Fock equations \eqref{HF}, by Lemma \ref{critical pt hf eq}  (iii), we see that the Hessian of $\mathcal E^V|_{\mathcal M}$ at $\Psi_\Phi$ evaluated at the tangent vector $\Theta_j(\psi)=\varphi_1\wedge\cdots \wedge \varphi_{j-1}\wedge\psi\wedge\varphi_{j+1}\wedge\cdots\wedge\varphi_N$ is given by
\[
\mathrm{d}^2(\mathcal E^V|_{\mathcal M})(\Psi_\Phi)\bigl[\Theta_j(\psi),\Theta_j(\psi)\bigr]
=2\bigl\langle\psi,(h_\Phi^{(j)}-\mu_j)\psi\bigr\rangle<0 \text{ for all } \psi\in X'\setminus\{0\}.
\]
By Lemma \ref{critical pt hf eq} (i), the map $\psi\mapsto \Theta_j(\psi)$ is linear and injective on $X'$, so its image is a subspace of $T_{\Psi_\Phi}\mathcal M$ of dimension at least $k$ on which the Hessian is negative definite.
 Hence the Morse index of $\mathcal E^V|_{\mathcal M}$ at $\Psi_\Phi$ is at least $k$, contradicting the bound $k-1$ established above. Thus we obtain $\mu_j\le \lambda_{N+k-1}(h_\Phi^{(j)})$  for   $1\le j\le N$.  

Finally, (ii) follows from (i) and Lemma \ref{lem:agmon}.
\end{proof}
We now turn to the proof of Theorem~\ref{thmpotential}. In view of  Theorem~\ref{thmminmax} and
Lemma~\ref{lem:minimax}, the main point is to show that $c_k^V(N)<\Sigma$ for all $k\ge1$.
We now fix the setting and the notation. Let $M\ge1$, $z_m>0$ and $R_m\in\R^3$ for $1\le m\le M$, and set
\begin{equation}\label{special v}
V(x):=-\sum_{m=1}^M\frac{z_m}{|x-R_m|},\qquad Z:=\sum_{m=1}^Mz_m,\qquad
\widetilde Z:=\sum_{m=1}^Mz_m|R_m|.
\end{equation}
We assume that $w\in L^{3/2}(\R^3)+L^\infty_\epsilon(\R^3)$ is even and satisfies
\begin{equation}\label{special w}
\lim_{R\to\infty}\bigl\|\bigl(|x|\,w(x)-c\bigr)_+\bigr\|_{L^\infty(\R^3\setminus B(0,R))}=0
\end{equation}
for some $c\ge0$.
Fix $\nu\in\mathbb S^2$, $k\ge1$, a $k$-dimensional subspace $E\subset C_c^\infty(B(0,1))$ with $L^2(\R^3)$-orthonormal basis $\psi_1,\cdots,\psi_k$. For $\omega\in \mathbb{S}^{k-1}$ and $R>0$, set
\begin{equation}\label{psi m}
\begin{aligned}
&\widetilde\psi_\omega:=\sum_{j=1}^k\omega_j\psi_j\in E,\  \ \ \ \ \psi_{R,\omega}(x):=R^{-3/2}\,\widetilde\psi_\omega\Big(\frac xR-2\nu\Big),\\
 &  m_\omega:=\int_{B(0,1)}\frac{|\widetilde\psi_\omega(x)|^2}{|x+2\nu|}\,dx, \ \ \ \   C_E:=\sum_{j=1}^k \|\nabla \psi_j\|_{L^2(\R^3)}^2.
\end{aligned}
\end{equation}
Then we have   
\begin{align*}
&\|\psi_{R,\omega}\|_{L^2(\R^3)}=\|\widetilde\psi_\omega\|_{L^2(\R^3)}=1,\ \ \ \psi_{R,-\omega}=-\psi_{R,\omega}, 
\\   &\operatorname{supp}\psi_{R,\omega}\subset B(2R\nu,R)\subset \R^3\setminus B(0,R),\ \ \ m_\omega\in \Big[\frac13,1\Big]   
\end{align*}
and the map $\omega\mapsto\psi_{R,\omega}$ is continuous   from $\mathbb{S}^{k-1}$ into $H^1(\mathbb R^3)$. Moreover,  by scaling, we see that
$$\|\nabla\psi_{R,\omega}\|_{L^2(\R^3)}^2=\frac{\|\nabla\widetilde\psi_\omega\|_{L^2(\R^3)}^2}{R^2}\le\frac {C_E}{R^2},\ \ \int_{\R^3}\frac{|\psi_{R,\omega}|^2}{|x|}dx=\frac{1}{R}\int_{B(0,1)}\frac{|\widetilde\psi_\omega|^2}{|x+2\nu|}dx=\frac{m_\omega}{R}, \ \ \int_{\mathbb R^3}\frac{|\psi_{R,\omega}|^2}{|x|^2}dx\le\frac1{R^2}.
$$ 
In the following lemma, the number $n\ge0$ of orbitals   is arbitrary,
because the proof of Theorem~\ref{thmpotential} proceeds by induction on the number of
particles.
\begin{lem}\label{test functions}
 Let  $n\ge0$, $k\ge 1$ and $R>0$ and let $V$, $w$, $\psi_{R,\omega}$, $m_\omega$ and $C_E$ be as in \eqref{special v}--\eqref{psi m}.  Suppose that $\varphi^{(R)}_1,\cdots,\varphi^{(R)}_n\in H^1(\mathbb R^3)$ are orthonormal in $L^2(\R^3)$ with $\operatorname{supp}\varphi^{(R)}_j\subset B(0,R/2)$. Define  
$$
f(\omega):=\varphi^{(R)}_1\wedge\cdots\wedge\varphi^{(R)}_n\wedge\psi_{R,\omega} $$
  for $\omega\in \mathbb{S}^{k-1}$ ($f(\omega)=\psi_{R,\omega}$ if  $n=0$). Then $f$ is a continuous odd map from $\mathbb S^{k-1}$ into $\mathcal M$ with $N=n+1$. Moreover,  there exists $R_0>0$ depending only on $w$ and $\max_{1\le m\le M}|R_m|$ such that for all $R\ge R_0$ and $\omega \in \mathbb{S}^{k-1}$, 
$$\mathcal E^V(f(\omega))\le\mathcal J^V(\varphi^{(R)}_1,\cdots,\varphi^{(R)}_n)-\frac{\big(Z-(c+\epsilon_R)\,n\big)m_\omega }{R}+\frac{C}{R^2}\Big(1+\big\||x|\rho_R\big\|_{L^1(\R^3)}\Big),$$
where $\rho_R:=\sum_{j=1}^n|\varphi^{(R)}_j|^2$ ($\rho_R:=0$ if $n=0$), $\epsilon_R:=\bigl\|\bigl(|x|\,w(x)-c\bigr)_+\bigr\|_{L^\infty(\R^3\setminus B(0,R/2))}\to0$ as $R\to\infty$,  and $C$ depends only on $C_E$, $c$ and $\widetilde{Z}$.
\end{lem}
\begin{proof}
  Since $\operatorname{supp}\varphi_j^{(R)}\subset B(0,R/2)$ and $\operatorname{supp}\psi_{R,\omega}\subset\mathbb R^3\setminus B(0,R)$, we have $\varphi_j^{(R)}\psi_{R,\omega}\equiv0$, so $$
(\varphi_1^{(R)},\cdots,\varphi_n^{(R)},\psi_{R,\omega})\in\mathcal M_{n+1} \ \text{ and }\ \varphi^{(R)}_1\wedge\cdots\wedge\varphi^{(R)}_n\wedge\psi_{R,\omega}\in \mathcal{M}\ \text{ with }\ N=n+1.
$$
Since  the Slater determinant is linear in each entry and
$\psi_{R,-\omega}=-\psi_{R,\omega}$, the map $f$ is odd. Moreover, for
$\omega,\omega'\in\mathbb S^{k-1}$,
\[
\|f(\omega)-f(\omega')\|_{H^1(\R^{3(n+1)})}
\le\sqrt{(n+1)!}\,\|\psi_{R,\omega}-\psi_{R,\omega'}\|_{H^1(\R^3)}
\prod_{j=1}^n\|\varphi^{(R)}_j\|_{H^1(\R^3)}
\]
(see the proof of Lemma \ref{critical pt hf eq} (i)), so that $f$ is continuous, because $\omega\mapsto\psi_{R,\omega}$ is continuous from $\mathbb{S}^{k-1}$ into $H^1(\R^3)$.

Next, we compute $\mathcal E^V(f(\omega))$.
Note that for $R\ge2\max_{1\le m\le M}|R_m|$,   if $x\in \R^3\setminus B(0,R)$  and $y\in B(0,R/2)$,
\begin{align*}
     \Big|\frac{1}{|x-R_m|}-\frac{1}{|x|}\Big|=\frac{\big||x|-|x-R_m|\big|}{|x-R_m||x|}\le \frac{2|R_m|}{|x|^2} \ \text{ and  } \ \Big|\frac{1}{|x-y|}-\frac{1}{|x|}\Big|=\frac{\big||x|-|x-y|\big|}{|x-y||x|}\le \frac{2|y|}{|x|^2}\le \frac{2|y|}{R^2}.
\end{align*}
Recall that $\epsilon_R =\big\|\big(|x|\,w(x)-c\big)_+\big\|_{L^\infty(\mathbb{R}^3\setminus B(0,R/2))}$, which tends to zero as $R\to\infty$ by \eqref{special w}. Then
there exists $R_0\ge2\max_{1\le m\le M}|R_m|$, depending only on $w$ and
$\max_{1\le m\le M}|R_m|$, such that $\epsilon_R\le1$ for all $R\ge R_0$. If $|x|\ge R$, $|y|\le R/2$, then we have $|x-y|\ge R/2$, and hence 
$$
w(x-y) \le\frac{c+\epsilon_R}{|x-y|} \ \text{ for a.e.\ }(x,y)\text{ with }|x|\ge R\text{ and }|y|\le R/2.
$$
Then we obtain
\begin{align*}
 \int_{\R^3 }V|\psi_{R,\omega} |^2dx&=-\int_{\R^3}\frac{Z}{|x|}|\psi_{R,\omega}|^2dx+\sum_{m=1}^Mz_m\int_{\R^3 }\Big(\frac{1}{|x|}- \frac{1}{|x-R_m|}\Big) |\psi_{R,\omega} |^2dx\\
&\le - Z \int_{\R^3}\frac{|\psi_{R,\omega} |^2}{|x|}dx+2\sum_{m=1}^Mz_m|R_m|\int_{\R^3}\frac{|\psi_{R,\omega} |^2}{|x|^2}dx\le -\frac{Z}{ R}m_\omega+\frac{2\widetilde{Z}}{R^2} 
\end{align*}
and
\begin{align*}
\int_{\R^3 } (w\ast \rho_R     ) |\psi_{R,\omega} |^2dx&\le (c+\epsilon_R)\iint_{\R^3\times \R^3}  \Big(\frac{1}{|x|}+\frac{2|y|}{R^2}\Big)\rho_R(y) |\psi_{R,\omega}(x) |^2dxdy\\
&\le(c+\epsilon_R)\Big(\frac{m_\omega n}{R}   +\frac{2}{R^2}\big\||x|\rho_R\big\|_{L^1(\R^3)}\Big),
\end{align*} 
where we used the fact that $\|\rho_R\|_{L^1(\R^3)}= \sum_{j=1}^n\|\varphi_j^{(R)}\|_{L^2(\R^3)}^2=n .$
Since $\varphi_j^{(R)}\psi_{R,\omega}\equiv0$, the exchange terms in \eqref{def:J} vanish and $\sum_{j=1}^nD(\varphi_j^{(R)},\psi_{R,\omega})=\int_{\R^3}(w*\rho_R)|\psi_{R,\omega}|^2dx$, so that for $R\ge R_0$,
\begin{align*}
\mathcal E^V(f(\omega))&=\mathcal J^V(\varphi_1^{(R)},\cdots,\varphi_n^{(R)})+\|\nabla\psi_{R,\omega}\|_{L^2}^2+\int_{\mathbb R^3}V|\psi_{R,\omega}|^2dx+\int_{\mathbb R^3}(w*\rho_R)|\psi_{R,\omega}|^2dx \\
&\le \mathcal J^V(\varphi_1^{(R)},\cdots,\varphi_n^{(R)})-\frac{\big(Z-(c+\epsilon_R)\,n\big)\,m_\omega}{R}+\frac{2\widetilde{Z}+C_E+2(c+1)\big\||x|\rho_R\big\|_{L^1(\R^3)}}{R^2}.
\end{align*} 
This proves the claim with $C =\max\{C_E+2\widetilde Z,\ 2(c+1)\}$.
\end{proof}

\begin{proof}[Proof of Theorem \ref{thmpotential}]
We write 
$$
\Sigma_{n}:=\min_{1\leq k\leq n}\{J^{V}(n-k)+J^{0}(k)\} \ \text{ for } \ 1\le n\le N.
$$
Since $(N-1)S\|w_{-}\|_{L^\frac32(\R^3)}\le 1$, by Lemma \ref{lem:energy} (ii), we obtain $J^{0}(k)=0$ for all $1\le k\le N$,  and thus by Lemma \ref{lem:minimax} (i) and (ii) with $k=1$, 
$$
\Sigma_{n}=\min_{0\leq k\leq n-1}J^V(k)=J^V(n-1) \ \text{ for } \ 1\le n\le N.
$$
We prove the following statement by induction on $n$, for $1\le n\le N$:
\begin{equation}\label{induction}
 \ c_k^V(n)<\Sigma_n\ \ \text{for all }k\ge1.
\end{equation}
If $n=1$, $\Sigma_1=J^V(0)=0$. On the other hand, by Lemma \ref{test functions} with $n=0$ and the fact that $m_\omega\ge \frac13$,  we have
\begin{align*}
c_k^V(1)\le \max_{\omega\in  \mathbb S^{k-1}} \mathcal E^V(\psi_{R,\omega}) \le \max_{\omega\in  \mathbb S^{k-1}} \Big(-\frac{Zm_\omega}{ R}+\frac{C }{R^2}\Big)\le -\frac{Z}{3R}+\frac{C}{R^2}<0
\end{align*} 
for large $R>0$, which implies that $c_k^V(1)<\Sigma_1=0$ for $k\ge 1$. Assume that \eqref{induction} holds for some $n$ with $1\le n\le N-1$. By   \eqref{induction} with $k=1$ and Lemma \ref{lem:minimax} (i), we have
$$
J^V(n)=c_1^V(n)<\Sigma_n,
$$
and thus by Theorem \ref{thmminmax}, there exists a Hartree--Fock minimizer $\Phi=(\varphi_1,\cdots,\varphi_n)$ for $J^V(n)$ such that $e^{a|x|}\varphi_{j},e^{a|x|}\nabla \varphi_{j}\in L^{2}(\R^{3})$ for all $1\leq j\leq n$. We cut off each $\varphi_j$ outside $B(0,R/2)$ and orthonormalize. Then, for all sufficiently large $R>0$, we obtain   $L^2(\R^3)$-orthonormal functions $\varphi_1^{(R)}, \cdots ,\varphi_{n}^{(R)}$  with support in $B(0,R/2)$ such that
$$
\mathcal{E}^V(\varphi_1^{(R)}\wedge \cdots \wedge\varphi_{n}^{(R)})\le J^V(n)+o_R(1)R^{-1}  \ \textup{ and  } \ \sum_{j=1}^n\| \varphi_j-\varphi_j^{(R)}\|_{H^1(\R^3)}=o_R(1)R^{-1}.
$$
Then since $cn\le c(N-1)<Z$ and $m_\omega\ge \frac13$, by Lemma \ref{test functions}, we see that for large $R>0$,
\begin{align*}
c_k^V(n+1)&\le \max_{\omega\in \mathbb{S}^{k-1}}\mathcal E^V(f(\omega))\\
&\le\mathcal J^V(\varphi_1^{(R)},\cdots,\varphi_n^{(R)})-\frac{\big(Z-(c+\epsilon_R) n\big) }{3R}+\frac{C}{R^2}\Big(1+\big\||x|\rho_R\big\|_{L^1(\R^3)}\Big)\\
&\le J^V(n)-\frac{Z-cn}{3R}+o_R(1)R^{-1}<J^V(n)=\Sigma_{n+1},
\end{align*}
 where we used that $\epsilon_R\to0$ as $R\to\infty$ and that
$\bigl\||x|\rho_R\bigr\|_{L^1(\R^3)}\le C$ for some $C>0$ independent of $R$, which follows
from the exponential decay of the functions $\varphi_j$. Thus we prove \eqref{induction} for all $1\le n\le N$.  By Lemma \ref{lem:minimax} (ii) and (iii) and the fact that $c_k^V(N)<\Sigma_N$ for $k\geq 1$, we see that $c_k^V(N)$ is nondecreasing in $k$ and converges to $\Sigma_N$. Since $c_k^V(N)<\Sigma_N$ for all $k\geq 1$, the set $\{c_k^V(N)\}_k$ is infinite. Since $c_k^V(N)\ge c_1^V(N)=J^V(N)$, all these values   lie in $[J^V(N),\Sigma_N)$, and by Theorem \ref{thmminmax}, each of them is a critical value of $\mathcal E^V|_{\mathcal M}$. Hence $\mathcal E^V$ has infinitely many critical points on $\mathcal M$ with energies in $[J^V(N),\Sigma_N)$ converging to $\Sigma_N$.
\end{proof} 

\section{\bf Appendix: Exponential decay of Hartree--Fock orbitals}
In this appendix, we prove the exponential decay of solutions of the Hartree--Fock equations with negative multipliers.
This property was used
in the proof of Theorem~\ref{thmpotential} to truncate the orbitals. The proof follows the
classical argument of Agmon \cite[Chapter~5]{Agmon}, and we include it for completeness.

\begin{lem}\label{lem:agmon}
    Let $V,w\in L^{3/2}(\R^{3})+L^{\infty}_{\e}(\R^{3})$ with $w$ even. If $\Phi=(\varphi_{1},\cdots,\varphi_{N})\in (H^{1}(\R^{3}))^{N}$ satisfies
    \begin{equation}\label{hf neg mu}
        h_{\Phi}\varphi_{j}=\mu_{j}\varphi_{j} \text{ with } \mu_{j}<0 
    \end{equation}
    for $1\leq j\leq N$, then  for all $1\leq j\leq N$,
    \begin{align*}
        e^{a|x|}\varphi_{j}, e^{a|x|}\nabla \varphi_{j}\in L^{2}(\R^{3}),
    \end{align*}
where $a=\frac{1}{2}\sqrt{\min_{1\le i\le N}(-\mu_{i})}>0$.
Moreover, if $V\in L^{p}(\R^{3})+L^{\infty}_{\e}(\R^{3})$ for some $p>3/2$, then 
$$
|\varphi_{j}(x)|\leq Ce^{-a|x|}  \text{ for a.e. } x\in \R^{3} \text{ and all } 1\le j\le N
$$ for some constant $C>0$.
\end{lem}
\begin{proof}
  For $L>1$, we define 
$$
 g(x):= \exp(a\min\{|x|,L\}),
$$
where   $a=\frac{1}{2}\sqrt{\min_{1\le i\le N}(-\mu_{i})}$.
Note that   $g\varphi_j\in H^1(\R^3)$ because $g$ is a bounded Lipschitz function. Since
\begin{align*}
&\int_{\R^3}|\nabla (g\varphi_j)|^2dx=\int_{\R^3}|\nabla g|^2\varphi_j^2+g^2|\nabla \varphi_j|^2+2g\varphi_j \nabla g\cdot \nabla \varphi_j dx,\\
&\int_{\R^3}\nabla (g^2\varphi_j)\cdot \nabla \varphi_jdx=\int_{\R^3} g^2|\nabla \varphi_j|^2+2g\varphi_j\nabla g\cdot \nabla \varphi_jdx,
\end{align*}
we have
$$
\langle g^2\varphi_j , -\Delta \varphi_j\rangle=\|\nabla(g\varphi_j)\|_{L^2(\R^3)}^2-\int_{\R^3}|\nabla g|^2\varphi_j^2dx.
$$
Then  by \eqref{def:h} and \eqref{hf neg mu}, we see that
  \begin{align*}
  & \|\nabla(g\varphi_j)\|_{L^2(\R^3)}^2-\mu_j \| g\varphi_j \|_{L^2(\R^3)}^2-\int_{\R^3}|\nabla g|^2\varphi_j^2dx =  \langle g^2\varphi_j, (-\Delta-\mu_j) \varphi_j\rangle\\
&=-\langle g^2\varphi_j,  V \varphi_{j}\rangle_{L^{2}(\R^{3})}-\sum_{1\leq k\leq N}\Big(\langle w* \varphi_{k} ^{2}, g^2\varphi_{j}^2\rangle_{L^{2}(\R^{3})}-\langle w*(\varphi_{k}\varphi_{j}) ,g^2\varphi_{k}\varphi_j \rangle_{L^{2}(\R^{3})}\Big).
\end{align*}
    Summing  over $j$, since $|\nabla g|=ag{\bf 1}_{B(0,L)}$, we obtain
\begin{equation}\label{agmon1}
\begin{aligned}
&\sum_{j=1}^N\Big(\|\nabla(g\varphi_j)\|_{L^2(\R^3)}^2-\mu_j \| g\varphi_j \|_{L^2(\R^3)}^2-a^2\| g\varphi_j \|_{L^2(B(0,L))}^2\Big)\\
&=-\sum_{j=1}^N\langle g\varphi_j  ,  V g\varphi_{j}\rangle_{L^{2}(\R^{3})}-\sum_{1\leq j,k\leq N}\Big(\langle w_{kk}, g^2\varphi_{j}^2\rangle_{L^{2}(\R^{3})}-\langle w_{kj},g^2\varphi_{k}\varphi_j \rangle_{L^{2}(\R^{3})}\Big),
\end{aligned}
\end{equation}
where $w_{kl}:=w*(\varphi_{k}\varphi_{l})$.
Note that by Lemma \ref{lem:L32Le} (i), $w_{kl}\in L^{3/2}(\R^{3})+L^{\infty}_{\e}(\R^{3})$.
  For $U\in\{V\}\cup\{w_{kl}:1\le k,l\le N\}$ and for $\e=\frac{a^2}{ 2N+1 }>0$, let $\widetilde U\in L^{3/2}(\R^3)$ with $\|U-\widetilde U\|_{L^\infty(\R^3)}\le \epsilon$. Then for $1\le j\le N$,
\begin{equation}\label{agmon2}
\begin{aligned}
\int_{\R^3}|U|g^2\varphi_j^2\,dx&\leq \e\int_{\R^{3}}g^2 \varphi_{j}^2 dx+\int_{\R^{3}}|\widetilde U|g^2 \varphi_{j}^2 dx\\
&\le \epsilon  \| g\varphi_{j} \|_{L^2(\R^3)}^2+\int_{B(0,R)}|\widetilde U| g^2 \varphi_{j}^2 dx+ \|\widetilde U\|_{L^{3/2}(\R^3\setminus B(0,R))} \|g\varphi_{j}\|_{L^{6}(\R^{3})}^2 \\
&\le\epsilon\|g\varphi_j\|_{L^2(\R^3)}^2+S(e^{2aR}\|\widetilde U\|_{L^{3/2}(\R^3)}\|\nabla\varphi_j\|_{L^2(\R^3)}^2+ \|\widetilde U\|_{L^{3/2}( \R^3 \setminus B(0,R))}\|\nabla(g\varphi_j)\|_{L^2(\R^3)}^2).
\end{aligned}
\end{equation} 
Fix $R>0$ so large that $S\big(\|\widetilde V\|_{L^{3/2}(\R^3\setminus B(0,R))}+\sum_{1\le k,l\le N}\|\widetilde {w_{kl}}\|_{L^{3/2}(\R^3\setminus B(0,R))}\big)\le\frac1{6}$. Note that $R$ is independent of  $L$.
By \eqref{agmon2} and the fact that 
$$
|\langle w_{kj},g^2\varphi_k\varphi_j\rangle_{L^{2}(\R^{3})}|\le\frac12\int_{\R^3}|w_{kj}|g^2(\varphi_k^2+\varphi_j^2)dx,
$$ we see that 
\begin{equation}\label{interaction estimates} 
\begin{aligned}
&\sum_{j=1}^N |\langle g\varphi_j  ,  V g\varphi_{j}\rangle_{L^{2}(\R^{3})}|+\sum_{1\leq j,k\leq N}\Big(|\langle w_{kk}, g^2\varphi_{j}^2\rangle_{L^{2}(\R^{3})}|+|\langle w_{kj},g^2\varphi_{k}\varphi_j \rangle_{L^{2}(\R^{3})}|\Big)\\
&\le C \sum_{j=1}^N\| \nabla\varphi_{j}\|_{L^{2}(\R^{3})}^2+\sum_{j=1}^N\Big(\frac12 \|\nabla(g\varphi_j)\|_{L^2(\R^3)}^2+a^2 \| g\varphi_{j} \|_{L^2(\R^3)}^2\Big) 
\end{aligned}
\end{equation}
where $C$ is a constant independent of $L$.
Since $-\mu_j\ge 4a^2$ and $\|g\varphi_j\|_{L^2(B(0,L))}\le\|g\varphi_j\|_{L^2(\mathbb R^3)}$, by \eqref{agmon1} and \eqref{interaction estimates}, we see that 
\begin{align*}
\sum_{j=1}^N\Big(\frac12 \|\nabla(g\varphi_j)\|_{L^2(\R^3)}^2+ 2a^2 \| g\varphi_{j} \|_{L^2(\R^3)}^2\Big) \le  C \sum_{j=1}^N\| \nabla\varphi_{j}\|_{L^{2}(\R^{3})}^2.
\end{align*}
Letting $L\to \infty$,  since $g|\nabla\varphi_j|\le|\nabla(g\varphi_j)|+a g|\varphi_j|$, by the monotone convergence theorem, we obtain
    \begin{align*}
        e^{a|x|}\varphi_{j}, e^{a|x|}\nabla \varphi_j\in L^{2}(\R^{3}).
    \end{align*}

Next, we assume that $V\in L^{p}(\R^{3})+L^{\infty}_{\e}(\R^{3})$ for some $p>3/2$. Then
$V\in L^{3/2}(\R^{3})+L^{\infty}_{\epsilon}(\R^{3})$, so that the above results apply. Indeed, for every $\epsilon>0$, there exists   $V_p\in L^{p}(\R^{3})$ such that $\|V-V_p\|_{L^{\infty}(\R^{3})}\leq \e$. Note that since
$$
\int_{\R^3}|V_p|^{3/2}\mathbf 1_{\{|V_p|>\e\}}dx\le\e^{3/2-p}\int_{\R^3}|V_p|^pdx<\infty \ \text{ and } \ \|V_p\mathbf 1_{\{|V_p|\le\e\}}\|_{L^\infty(\R^3)}\le\e,
$$
we have  $V\in L^{3/2}(\R^{3})+L^{\infty}_{\e}(\R^{3})$.
 For $1\leq j\leq N$, we define
\begin{align*} 
    f_{j}:= (V_p-V)\varphi_{j}+\sum_{1\leq k\leq N, k\not=j} \Big(-(w*\varphi_{k}^{2} )\varphi_{j}+(w*(\varphi_{k}\varphi_{j}))\varphi_{k}\Big).
\end{align*}
Then $\varphi_{j}$ satisfies $(-\Delta-\mu_j+V_p)\varphi_{j}=f_{j}$. Since $w*(\varphi_{k}\varphi_{l})\in L^{\infty}(\R^{3})$ (see Lemma \ref{lem:L32Le} (i)), we have $f_{j}\in L^{2}(\R^{3})$. Moreover, letting $q:=\min\{p,2\}$, by H\"older's inequality, for any $x\in\R^3$,
\[
\|V_p-\mu_j\|_{L^q(B(x,2))}\le C\bigl(\|V_p\|_{L^p(\R^3)}+|\mu_j|\bigr)
\quad\text{and}\quad
\|f_j\|_{L^q(B(x,2))}\le C\|f_j\|_{L^2(B(x,2))},
\]
where $C>0$ is a constant independent of $x$. Thus, by \cite[Theorem 4.1]{HL}, for any $x\in \R^{3}$,
\begin{align}\label{phijMoser}
    \|\varphi_{j}\|_{L^{\infty}(B(x,1))}\leq C(\|\varphi_{j}\|_{L^{2}(B(x,2))}+\|f_{j}\|_{L^{2}(B (x,2))}), 
\end{align}
where $C>0$ is a constant independent of $x$.
For $x\in \R^{3}$ with $|x|\geq 4$,  we have $|y|>|x|-2$ for all $y\in B(x,2)$, and thus
\begin{align*}
    \|\varphi_{j}\|_{L^{2}(B(x,2))}\leq e^{-a(|x|-2)}\|e^{a|\cdot|}\varphi_{j} \|_{L^{2}(B(x,2))}\leq e^{-a(|x|-2)}\|e^{a|\cdot|}\varphi_{j} \|_{L^{2}(\R^{3})}.
\end{align*}
Combining these facts with $|f_{j}|\leq C\sum_{k=1}^{N}|\varphi_{k}|$, \eqref{phijMoser} implies
\begin{align*}
    |\varphi_{j}(x)|\leq C e^{-a|x|} \text{ for a.e. } x\in \R^{3} \text{ and all } 1\le j\le N,
\end{align*} 
where,  for $|x|<4$, we use $\|\varphi_j\|_{L^2(\R^3)}+\|f_j\|_{L^2(\R^3)}<\infty$ to bound the right-hand side of    \eqref{phijMoser}.
\end{proof} 
\subsection*{Acknowledgements}
S. Jin was supported by the National Research Foundation of Korea (NRF) grant funded by the Korea government (MSIT) (No. RS-2023-00213407).

\end{document}